\documentclass{agujournal2019}

\usepackage{amsmath,amssymb,bm}
\usepackage{booktabs}
\usepackage{graphicx}
\usepackage{url} %
\usepackage{soul}
\newcommand{\figDatasetedm}{figures/fig_final_dataset_edm.pdf}
\newcommand{\figComparecombined}{figures/fig_final_compare_combined.pdf}
\newcommand{\figNudgedev}{figures/fig_final_nudge_deviation.pdf}
\newcommand{\figHorizon}{figures/fig_final_horizon.pdf}

\usepackage{xcolor}

 \makeatletter
\@ifundefined{textcolor}{}{} \makeatother

\journalname{Geophysical Research Letters}
\newcommand{\figWithinbasin}{figures/fig_final_within_basin.pdf}
\newcommand{\figControllability}{figures/fig_final_controllability.pdf}
\newcommand{\figMultiref}{figures/fig_final_multiref_nd.pdf}
\newcommand{\figTauscan}{figures/fig_final_tau_scan_residual.pdf}

\begin{document}

\title{Test-time steering of AI models to out-of-distribution gray-swan extremes}

\authors{Moein Darman\affil{1}, Dorian S. Abbot\affil{2}, and Ashesh Chattopadhyay\affil{1}}
\affiliation{1}{Department of Applied Mathematics, University of California, Santa Cruz, Santa Cruz, CA 95060, USA}
\affiliation{2}{Department of the Geophysical Sciences, University of Chicago, Chicago, IL, USA}
\correspondingauthor{Ashesh Chattopadhyay}{aschatto@ucsc.edu}

\begin{keypoints} \item Machine learning emulators struggle to generalize to gray-swan extremes that are absent from their training data
\item Optimizing the initial condition fails to produce gray swans on long enough time horizons
\item Onsager--Machlup action minimization steers the emulator to these extremes, and we measure how its paths depart from the governing equations
\end{keypoints}

\begin{abstract}
We study gray swan regime transitions in a diffusion emulator of the Holton--Mass stratospheric model, a rough proxy for sudden stratospheric warming state transitions. If the emulator is trained without data in the transition region, it cannot produce transitions through direct sampling (rollout) or initial condition optimization. We show that it is possible to force the emulator to produce gray swan transitions by minimizing the Onsager--Machlup action over a trajectory. In the transition region the optimized path resembles true trajectories, with some expected deviation given that it was not trained there. Our results suggest that minimizing the Onsager--Machlup action can be used to generate plausible gray swan events in a diffusion emulator, although their physical fidelity will be somewhat limited in regions with limited training data.  This method should be applicable to diffusion-based operational atmospheric emulators.
\end{abstract}

\section*{Plain Language Summary}
Some of the most damaging potential weather and climate events have never been observed,
so no record exists from which to estimate their likelihood or anticipate how they might
unfold. Artificial-intelligence models of the atmosphere (emulators) are inexpensive to run, but are trained on historical data and typically do not produce events that have never been observed. Here we develop a technique that steers an emulator to produce unprecedented extreme weather and climate events, together with a test of how closely the result follows the physical equations. We demonstrate that this method works on an idealized model of sudden stratospheric warmings, which are linked with extreme surface weather such as polar vortex events in Chicago. The next step is to extend this work to state-of-the-art weather and climate emulators.

\section{Introduction}

High-impact, low-likelihood weather and climate extremes are the events for which the
observational record has the fewest samples, so their return periods
are the hardest to estimate. The limiting case is the ``gray swan'', an
event physically plausible yet absent from the
observed record~\cite{lin2016greyswan}. Gray-swan events can be generated in climate models via ensemble tilting \cite{ragone2018heatwaves,Webber2019,Lancelin2026} and
extreme-member resampling \cite{thompson2017unseen,fischer2023boosting,finkel2026rare},
but the high computational cost of these methods motivates the development of complementary approaches.

Data-driven emulators lower the cost of generating samples by orders of
magnitude. For example, GraphCast \cite{lam2023graphcast}, FourCastNet \cite{pathak2022fourcastnet}, and NeuralGCM
\cite{kochkov2024neuralgcm} match numerical weather prediction in normal (non-extreme) conditions at a fraction
of its cost and make million-member ensembles feasible
\cite{mahesh2024ensembles}. But emulators are often not trustworthy in the tails of their probability distribution and for gray-swan events~\cite{zhang2025numerical}. For example, FourCastNet trained without strong tropical cyclones could not extrapolate
to them
\cite{sun2024grayswan} and the emulator literature documents systematic
underdispersion and damped extremes across many scenarios
\cite{watson2022extremes,campsvalls2025ai}.

The goal of this paper is to develop a method to force emulators to produce out-of-distribution gray-swan events in as physically realistic a way as possible. Our test system is the Holton--Mass (HM) model
of the winter stratosphere \cite{holtonmass1976}, which is stochastically forced and has two metastable states (weak and strong vortex) with transitions between them. Transitions between the strong and weak vortex states are a rough proxy for sudden stratospheric warmings (SSWs).  We train an elucidated diffusion model (EDM)~\cite{karras2022edm} emulator on the HM model with no training data from the transitions, such that transitions are gray-swan events for this system (physically possible, but never observed). On free rollout the emulator does not transition between vortex states, representing a failure to produce gray-swan events. We also could not cause transitions by optimizing the initial conditions using backpropagation. We then show that we can produce transitions by minimizing the Onsager--Machlup (OM) functional over a trajectory.

The OM functional assigns whole trajectories a probability density
\cite{onsager1953}. Freidlin--Wentzell (FW) theory characterizes the most
probable transition path to an extreme event as an action minimizer, the
\emph{instanton} \cite{freidlinwentzell2012,grafke2019numerical}. However,
these methods typically require access to the governing equations and many
computationally expensive evaluations of the numerical solver.
\citeA{raja2025} removed that requirement by treating candidate paths as
trajectories generated from the learned score function of the autoregressive
dynamics of the system. We adopt this score-based action and carry it from
molecular systems to an emulator of a geophysical flow, where the optimized
paths can be compared with known dynamics.

OM action minimization takes advantage of the fact that emulators are inherently differentiable. This work therefore builds on that of \citeA{Plotkin2019}, who used action minimization to optimize the intensity of tropical cyclones in a differentiable climate model. The most direct exploitation of differentiability of emulators has been to optimize the initial condition by backpropagating a target extreme through the network \cite{hakim2026grayswan,vonich2024predictability,Whittaker2026}. As mentioned above, this method does not work in our application. Initial-condition optimization works best at short lead times, where the gradients still have significant signal relative to noise. For a target far away from the initial condition in a chaotic system, the map from initial state to endpoint is either contractive or exponentially sensitive, so the gradient either vanishes or explodes. This is the vanishing- and exploding-gradient problem known from recurrent neural networks \cite{bengio1994longterm,pascanu2013difficulty}.

The eventual goal of this research is to extend the method we present here to an operational emulator. Applied there, action minimization would produce a storyline \cite{shepherd2016framework,shepherd2018storylines} for a prescribed unprecedented extreme, a
potentially physically plausible pathway to reach it, while maximizing the probability of the whole sequence. Because an optimizer can exploit emulator error to find an unphysical path, its output should be compared against the true dynamics, not just on the emulator that produced it. Here, the true dynamics can be run directly since we have access to the numerical model. Section~\ref{sec:discussion} discusses what this check would cost at operational scale and what could replace it.

\section{Methods}
\label{sec:methods}

\subsection{The Stochastic Holton--Mass Model}
\label{sec:hm}

Our test system is the HM wave--mean-flow model of stratospheric dynamics
\cite{holtonmass1976} in the stochastically forced, vertically resolved form of
\citeA{finkel2023short,finkel2023datadriven}. The model resolves a single planetary wave interacting
with the zonal-mean zonal wind on $25$ interior levels in $z\in[0,70]$~km. Let
$x=(X,Y,U)\in\mathbb{R}^{75}$ denote the state, where $X$ and $Y$ are the real
and imaginary parts of the complex wave streamfunction amplitude
$\Psi=X+\mathrm{i}Y$, and $U$ is the zonal-mean zonal wind. The drift $f(x)$ is
the HM quasi-geostrophic wave--mean-flow system forced by surface topography (Text~S3).

The stochastic form of the model adds white noise to this drift,
\begin{equation}
  \mathrm{d}x = f(x)\,\mathrm{d}t + \Sigma\,\mathrm{d}W_t,
  \label{eq:sde}
\end{equation}
where $\Sigma\in\mathbb{R}^{75\times 3}$ projects a three-dimensional Wiener
process $W_t$ onto the three largest-scale half-integer vertical modes of the
zonal wind. We integrate Equation~\ref{eq:sde} with
the Euler--Maruyama scheme,
\begin{equation}
  x_{n+1} = x_n + f(x_n)\,\Delta t_{\rm sim}
            + \sqrt{\Delta t_{\rm sim}}\;\Sigma\,\xi_n,
  \qquad \xi_n \sim \mathcal{N}(0,I_3),
  \label{eq:em}
\end{equation}
with $\Delta t_{\rm sim}=0.005$~days, and save the state once a day. From the
strong-vortex equilibrium and a fixed seed, this gives a $50{,}000$-day
reference trajectory. It contains $55$ transitions between the two vortex
states.

As diagnostics, we use the zonal wind $U(30\,\mathrm{km})$ and the vertically
integrated meridional eddy heat flux ($\mathrm{IHF}$),
\begin{equation}
  \mathrm{IHF}(z) = \int_{z_B}^{z} k\big(X Y_{z'} - Y X_{z'}\big)\,e^{-z'}\,\mathrm{d}z',
  \label{eq:ihf}
\end{equation}
where subscripts denote vertical derivatives. The basins are defined by the wind at
$30$~km. Basin $A$, the strong vortex, has $U\ge53.8$~m\,s$^{-1}$ there, basin $B$, the
weak vortex, has $U\le1.75$~m\,s$^{-1}$, and the intermediate region $C$ lies between
them. An $A\!\to\!B$ collapse is the model's analog of an SSW \cite{baldwin2021ssw}.

\subsection{Training Data and Normalization}
\label{sec:data}

\begin{figure}[t]
  \centering
  \includegraphics[width=0.92\linewidth]{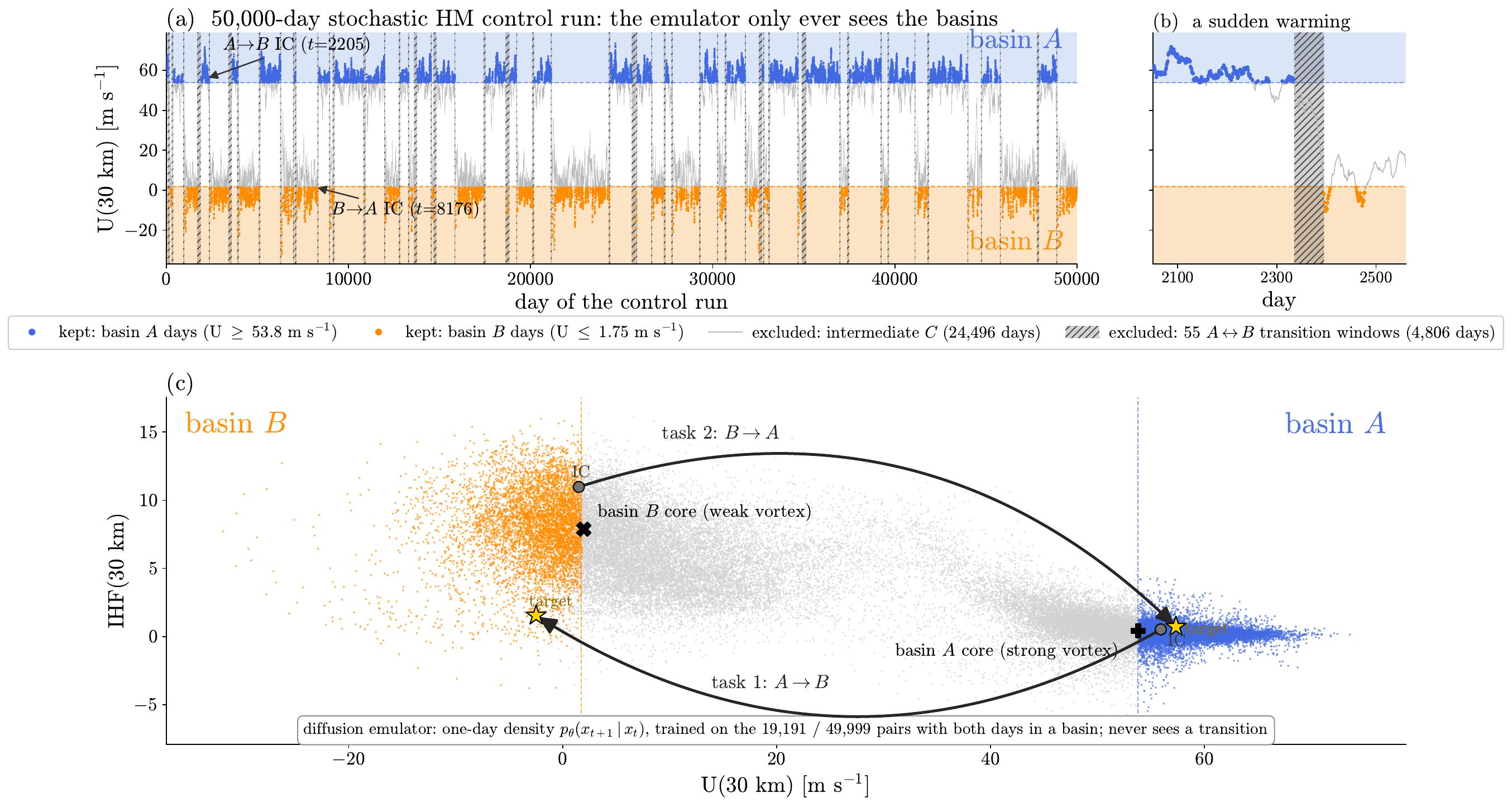}
  \caption{\textbf{Training data and HM model.}
  (a)~Zonal wind at 30~km, $U(30\,\mathrm{km})$, in the $50{,}000$-day stochastic Holton--Mass control run, with the two metastable
  basins shaded (basin~$A$, strong vortex, $U(30\,\mathrm{km})\ge53.8$~m\,s$^{-1}$; basin~$B$, weak
  vortex, $U(30\,\mathrm{km})\le1.75$~m\,s$^{-1}$). Pairs with both days inside a single basin
  (blue and orange) form the emulator's training set. The intermediate region~$C$ (gray) and the $55$
  transition windows (hatched gray) are excluded from training. Arrows mark the two initial conditions (ICs) shown in Figure~\ref{fig:compare}. (b)~An example of an excluded sudden warming. (c)~The training set in the plane of
  $U(30\,\mathrm{km})$ vs. the integrated meridional eddy heat flux $\mathrm{IHF}$, with both basins marked. Arrows show the two target transitions over $L=200$ days, each from a true initial condition (gray dot) to a true target state in the opposite basin (gold star). The emulator is trained on within-basin (A and B) variability only and never sees the transitions it later has to produce.}
  \label{fig:final-dataset}
\end{figure}

We train our emulator on pairs of $(x_t, x_{t+1})$ from the HM reference trajectory. We keep a pair in our training set only if both states are in the same basin, A or B. Figure~\ref{fig:final-dataset} shows the split and the two transitions the emulator later has to produce. Each state dimension is standardized by its mean and standard deviation over the reference trajectory (Text~S6).

\subsection{Conditional Diffusion Emulator}
\label{sec:edm}

We learn the one-step conditional density $p(x_{t+1}\mid x_t)$ of the
HM model, with $p_\theta$ its learned approximation and $\theta$ the
parameters of the neural network. The approximation is a conditional diffusion
model in the EDM parameterization \cite{karras2022edm} trained by denoising
score matching \cite{vincent2011,song2021sde}. The conditional score is derived
from the denoiser using Tweedie's formula \cite{efron2011},
$s_\theta(x_{t+1}\mid x_t)=\big(\mathcal{D}_\theta(x_{t+1};\tau,x_t)-x_{t+1}\big)/\tau^2$.
Evaluating the denoiser once at a fixed small noise level $\tau_{\rm pred}$,
with the current state as its input, gives a deterministic one-step predictor
$g_\theta(x_t)=\mathcal{D}_\theta(x_t;\tau_{\rm pred},x_t)$. Iterating it
generates the differentiable rollout of the initial-condition baseline. Sampling from $p_\theta(\cdot\mid x_t)$ with a $10$-step Heun sampler instead produces stochastic rollouts. The average of many samples gives the emulator's mean forecast $\mathbb{E}_{p_\theta}[x_{t+1}\mid x_t]$ of Section~\ref{sec:metrics}. We call the trained model the \emph{emulator}
throughout, and refer to these two ways of running it as its deterministic
predictor and its stochastic sampler.

\subsection{Onsager--Machlup Action Minimization}
\label{sec:om}

We score a candidate discrete path $X=(x_0,\dots,x_L)$ ($L=200$, $\Delta
t=1$~day) by the truncated OM action in the score-based formulation of
\citeA{raja2025},
\begin{equation}
  S[X] = \frac{1}{2D}\sum_{i=0}^{L-1}
    \Big[\underbrace{\tfrac{1}{2\Delta t}\,\|x_{i+1}-x_i\|^2}_{\text{path term}}
       + \underbrace{\tfrac{\Delta t}{2\zeta^2}\,\|s_\theta(x_{i+1}\mid x_i)\|^2}_{\text{score term}}\Big].
  \label{eq:om}
\end{equation}
The score term is the drift-norm term, since the learned
score plays the role of the drift here, and it favors states where the score
norm is small, which for our conditional score lie near the modes of the learned one-step density $p_\theta(\cdot\mid x_i)$. We use a score-noise level of
$\tau=0.5$, chosen by a score-noise scan. Since the endpoints are fixed, $\tau$ controls only the interior path's
plausibility. The path term keeps consecutive states close, so the path is smooth. With fixed endpoints $D$ only scales the action, so we set $D=1$, and $\zeta=1$ is a tuning choice. The full OM action would also contain a divergence term and a cross term,
$-\,(x_{i+1}-x_i)\cdot s_\theta/(2D\zeta)$.

We fix both endpoints (initial condition and the gray-swan state we want to steer the emulator into) and minimize Equation~\ref{eq:om} over the $L-1$ interior
states with L-BFGS \cite{liu1989lbfgs} from a linear-interpolation start.

\subsection{Initial-Condition Optimization Baseline}
\label{sec:hakim}

As a baseline we use the initial-condition optimization approach of
\citeA{hakim2026grayswan}. We perturb only $x_0$ and backpropagate an endpoint loss
through the differentiable $L$-fold rollout $g_\theta^{(L)}$,
\begin{equation}
  J(x_0) = \big\|g_\theta^{(L)}(x_0) - x_{\rm tgt}\big\|^2
           + \kappa\,\|x_0 - x_0^{\rm orig}\|^2,
  \label{eq:hakim}
\end{equation}
with the Adam optimizer \cite{kingma2015adam}. The weight $\kappa$ is swept logarithmically, and the operating point is chosen by a deterministic geometric rule at the elbow of the Pareto front of initial-condition drift $\|x_0-x_0^{\rm orig}\|$ against endpoint error. %

\subsection{Evaluation}
\label{sec:metrics}

We first evaluate each path using the basic condition of whether it reaches the prescribed target. If the path does reach the target, we next evaluate physical plausibility by comparing with true transition paths. Finally, we determine the path's deviation from the governing equations, relative to a true trajectory. To do this we integrate each state one day forward
in the true deterministic solver, written $F(x_i)$, and form the residual,
\begin{equation}
  r_i=\frac{x_{i+1}-F(x_i)}{\sigma_x}
     =\underbrace{\frac{x_{i+1}-\mathbb{E}_{p_\theta}[x_{i+1}\mid x_i]}{\sigma_x}}_{\text{emulator nudge }n_i}
     +\underbrace{\frac{\mathbb{E}_{p_\theta}[x_{i+1}\mid x_i]-F(x_i)}{\sigma_x}}_{\text{emulator deviation }e_i},
  \label{eq:resid}
\end{equation}
where $\sigma_x$ is the per-dimension standard deviation, and the emulator's mean one-day forecast
$\mathbb{E}_{p_\theta}[x_{i+1}\mid x_i]$ is the average of its stochastic
samples from $x_i$. The residual is the noise increment the HM model would need to match the optimized trajectory on that day. The
\emph{emulator nudge} $n_i$ is the part of the residual that the optimization adds
to the emulator's mean forecast. The \emph{emulator deviation} $e_i$ is the
distance between the emulator's mean forecast and $F(x_i)$, the denoised HM
model dynamics from the same state. %

We measure the size of each of the three vectors over a transition path by its squared norm, averaged
over the $L$ days of a path,
\begin{equation}
  R=\frac{1}{T_{\rm ref}\,L}\sum_{i=0}^{L-1}\|r_i\|^2,
  \qquad
  N=\frac{1}{T_{\rm ref}\,L}\sum_{i=0}^{L-1}\|n_i\|^2,
  \qquad
  E=\frac{1}{T_{\rm ref}\,L}\sum_{i=0}^{L-1}\|e_i\|^2.
  \label{eq:noise}
\end{equation}
Here, $T_{\rm ref}$ is the median of $\tfrac{1}{L}\sum_i\|r_i\|^2$ over all
$L$-day windows of the control run, so a true trajectory of the HM model gives
$R\approx1$. We refer to this value as the HM noise level. A path whose nudges
are as large as the HM noise gives $N\approx1$, and an emulator that agrees with
the HM model gives $E\approx0$. Since $r_i=n_i+e_i$, the three statistics are
related by $R=N+E+X$, where the cross term
$X=\tfrac{2}{T_{\rm ref}L}\sum_i n_i\cdot e_i$ is negative when the nudge
points against the emulator deviation. The residual is therefore not the sum of
the nudge and the deviation alone.

\subsection{Experimental Design}
\label{sec:design}

For each ordered basin pair we select initial conditions $x_t$ in the origin
basin with true target $x_{t+L}$ at horizon $L=200$. Phase-plane panels are
shaded by the reactive density of the transition into the target basin,
\begin{equation}
  \pi_{AB}(x) \;=\; Z_{AB}^{-1}\,\pi(x)\,q_A^-(x)\,q_B^+(x),
  \label{eq:reactdens}
\end{equation}
where $\pi$ is the stationary density and $q_A^-$, $q_B^+$ are the backward
and forward committors, estimated from the control run following
\citeA{finkel2023datadriven}.

To test how the results depend on the horizon, we repeat the OM optimization at
the shorter horizons $L\in\{10,25,50,100\}$ days. At $L=50$ and $100$, we use
pairs of states from true transitions that are $L$ days apart. At every horizon,
we also force the first initial condition of each direction to reach its $200$-day target in
only $L$ days.

\subsection{AI Usage}

We used Claude Fable 5.1 to assist with coding and improve writing. We reviewed, tested, and substantially revised all AI-assisted outputs and take full responsibility for the content of the published article.

\section{Results}
\label{sec:results}

\subsection{The Emulator Does Not Generalize to Transitions It Has Never Seen}
\label{sec:res-bias}

\begin{figure}[t]
  \centering
  \includegraphics[width=0.99\linewidth]{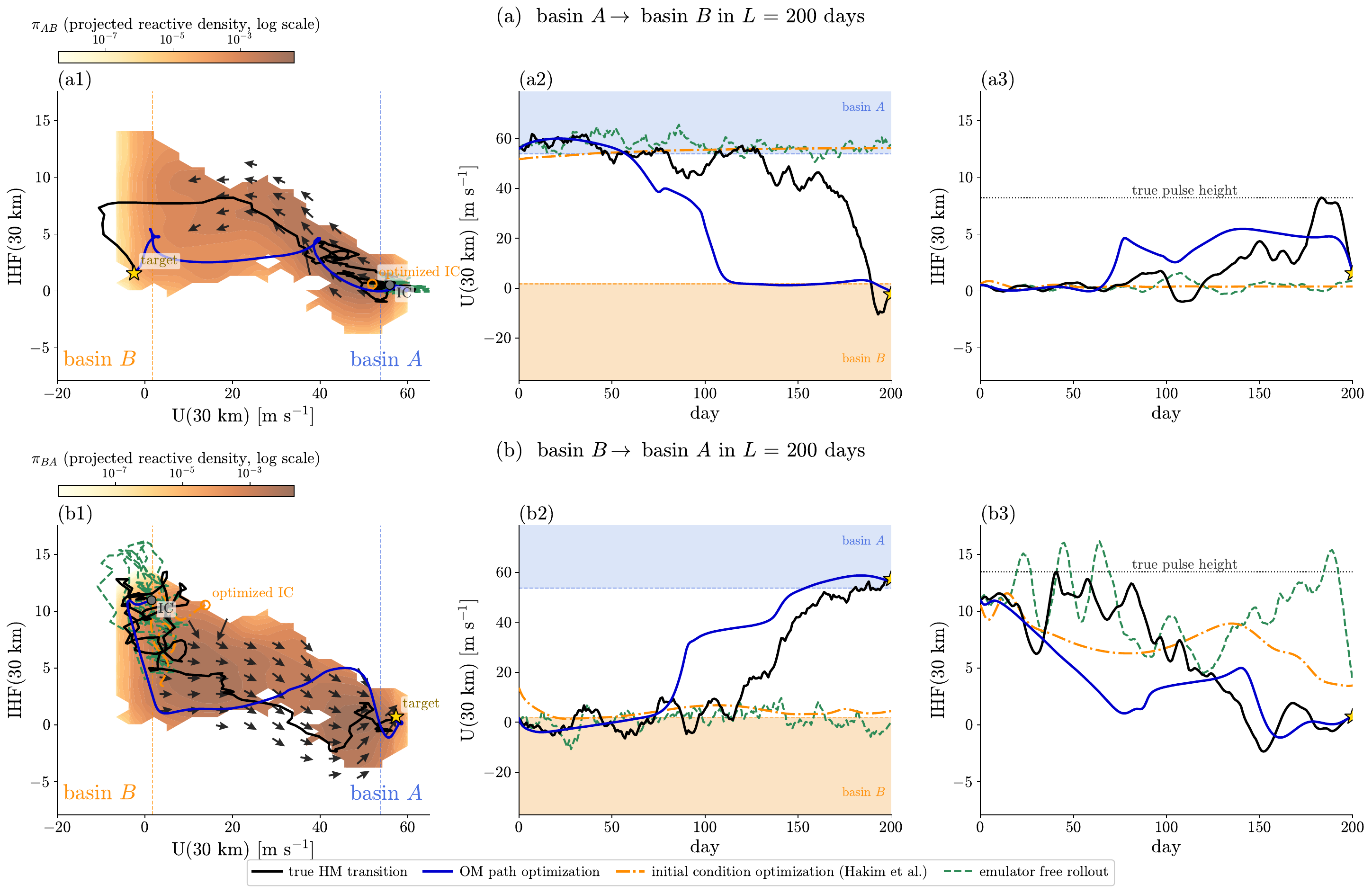}
  \caption{\textbf{True dynamics versus three emulator-based paths,
  (a)~$A\!\to\!B$ and (b)~$B\!\to\!A$ with $L=200$ days.} Each row runs from a
  shared true initial condition (IC) to the true endpoint state. There are four curves per
  row: the true Holton--Mass transition, Onsager--Machlup (OM) path optimization,
  initial-condition optimization \cite{hakim2026grayswan} (with its optimized IC as an open circle), and the emulator's free rollout.
  Columns are: (left) the $(U,\mathrm{IHF})(30\,\mathrm{km})$ phase plane of zonal wind and integrated meridional eddy heat flux over the
  projected reactive density (Equation~\ref{eq:reactdens}), the density of
  trajectories that are in transit between the basins, (middle) $U$ time series and (right) $\mathrm{IHF}$ time series, with the
  height of the true heat-flux pulse marked.}
  \label{fig:compare}
\end{figure}

The emulator is trained on one-step pairs with both days inside a basin, so
the $55$ transition windows of the control run are absent from its training
set (Figure~\ref{fig:final-dataset}(a,c)). None of the free rollouts from either basin reaches the other basin within the $200$-day horizon (green curves in
Figure~\ref{fig:compare}(a2,b2)). The emulator produces within-basin variability
and does not extrapolate to the transition missing from its data (does not produce gray-swan events).

\subsection{Perturbing the Initial Condition Does Not Reach the Target in 200 Days}
\label{sec:res-baseline}

Given that direct sampling does not produce a gray-swan transition, we next try optimizing the initial condition as a baseline (Section~\ref{sec:hakim}). We find that, at the Pareto elbow, the endpoint of the initial-condition baseline does not reach the target basin in either direction (Figure~\ref{fig:compare}(a1--a3,b1--b3)).

\subsection{Onsager--Machlup Action Minimization Generates Gray-Swan Transitions}
\label{sec:res-om}

\begin{figure}[t]
  \centering
  \includegraphics[width=0.99\linewidth]{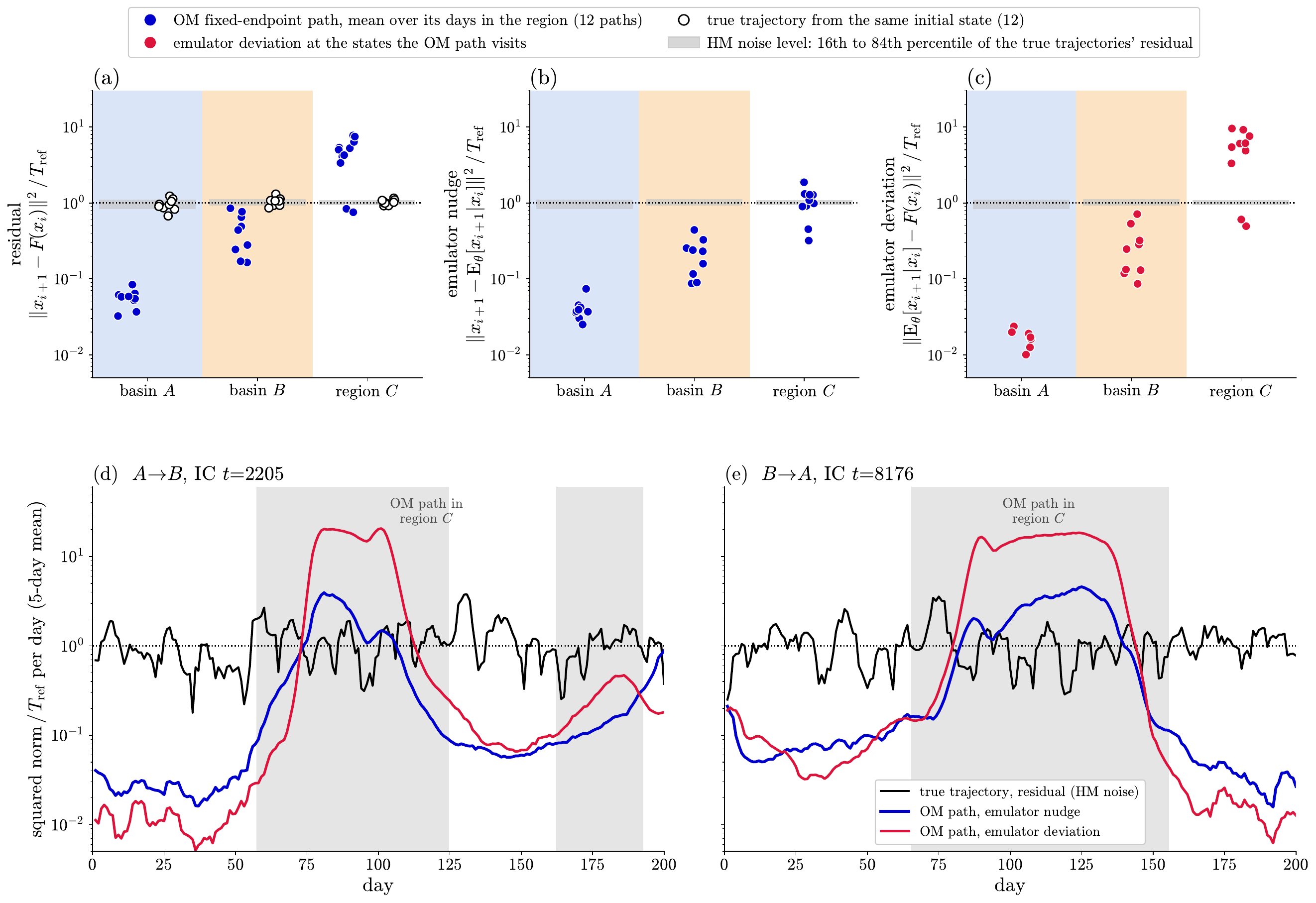}
  \caption{\textbf{Residual of the Onsager--Machlup (OM) paths against the Holton--Mass (HM) model, and its two terms, the emulator nudge and the emulator deviation.}
  (a--c)~The twelve fixed-endpoint OM paths, each averaged over the days it
  resides in basin $A$, basin $B$ or region $C$. (a)~Residual $R$, together with the
  twelve true trajectories from the same initial conditions. (b)~Emulator nudge
  $N$. (c)~Emulator deviation $E$ at the states the OM path visits. The three
  statistics are defined in Equation~\ref{eq:noise} and are normalized so that
  a true trajectory has a residual of about $1$ (dotted line). The gray band is
  the 16th to 84th percentile range of the residual of the true trajectories in
  that region, which is the HM noise level. (d,e)~The same quantities per day, as 5-day
  means, along the $A\!\to\!B$ and $B\!\to\!A$ paths of
  Figure~\ref{fig:compare}. The shading marks the days the OM
  path resides in region $C$.}
  \label{fig:nudgedev}
\end{figure}

\begin{figure}[t]
  \centering
  \includegraphics[width=0.99\linewidth]{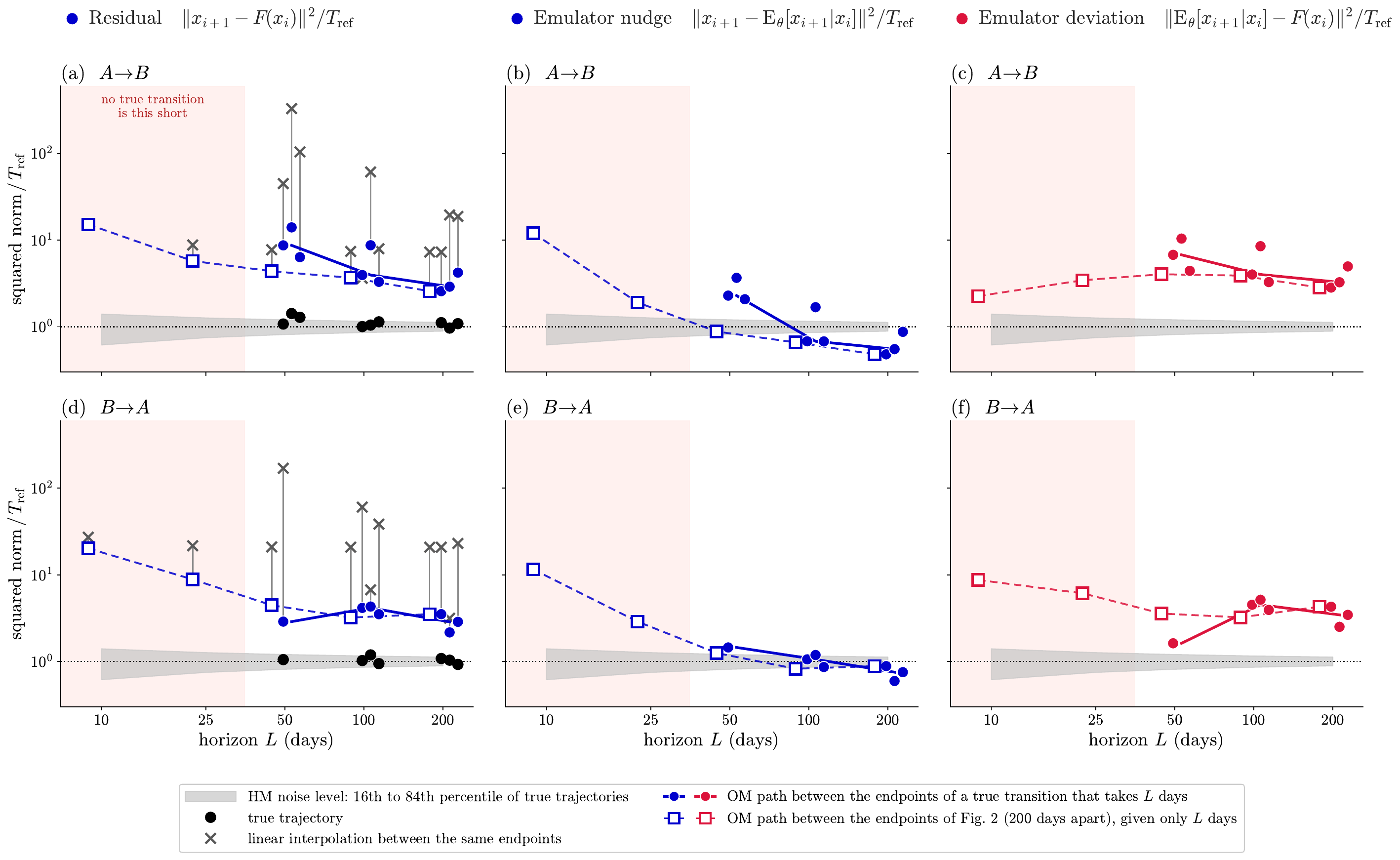}
  \caption{\textbf{Residual, emulator nudge and emulator deviation of the Onsager--Machlup (OM) paths against the horizon $L$.}
  (a--c)~$A\!\to\!B$ and (d--f)~$B\!\to\!A$. The three columns show the
  residual $R$, the emulator nudge $N$ and the emulator deviation $E$ of
  Equation~\ref{eq:noise}, each averaged over the $L$ days of a path. Filled
  circles are OM paths between the endpoints of a true transition that takes
  $L$ days. Such pairs exist only for $L$ of about $40$ days or more, and the
  shaded region marks the horizons that are shorter than any true transition.
  Hollow squares are OM paths between the endpoints of
  Figure~\ref{fig:compare}, which are $200$ days apart, when the optimization
  is given only $L$ days. The solid line joins the medians of the filled
  circles and the dashed line joins the hollow squares. In (a,d), each OM path
  is tied by a vertical line to the linear interpolation between the same
  endpoints (crosses), and the true trajectory between the same endpoints is
  shown in black. The gray band is the 16th to 84th percentile range of the
  residual over all $L$-day windows of the control run.}
  \label{fig:horizon}
\end{figure}

Conditioning the same emulator on an endpoint in the opposite basin
and minimizing the OM action (Equation~\ref{eq:om}) over the path interior produces a gray-swan transition
trajectory (Figure~\ref{fig:compare}). By construction, the path
reaches the prescribed endpoint wind for both $A\!\to\!B$ and $B\!\to\!A$
(Figure~\ref{fig:compare}(a2,b2)). As imposed by the action, such a path is a likely trajectory of the emulator.
Whether it is also a trajectory of the HM model, however, depends on
the emulator's skill, which we test in Figures~\ref{fig:nudgedev}
and~\ref{fig:horizon}.

We find three pieces of evidence that the optimized paths are physically
plausible. First, in the plane of zonal wind and integrated heat flux, the paths remain inside
the reactive density of the HM model for almost all of their crossing of region $C$
(Figure~\ref{fig:compare}(a1,b1)). They overlap with the
pathways that true transitions follow in this plane.

Second, the emulator nudges and deviations are not larger than the HM noise in the regions
where the emulator was trained (basins $A$ and $B$). In both of these basins the emulator nudges and deviations are on the order of $10^{-1}$ or less, as compared to a residual of about $1$ for the true trajectories (Figure~\ref{fig:nudgedev}).  In
region $C$, the emulator nudges are of similar size to the HM noise $\approx 1$, which is also consistent with the physical plausibility of the trajectories. The emulator deviation, in contrast, rises to as much as ten times higher than the HM residual in region $C$. This shows that while the trajectories are physically plausible, they are also not true trajectories of the HM model. Nevertheless, at the $200$-day horizon, the residual of every OM path is smaller than the residual of
linear interpolation between the same endpoints, which is where the
optimization starts (Figure~\ref{fig:horizon}(a,d)). This shows that OM action minimization improves physical realism in the untrained region relative to an uninformed prior.

Third, the emulator nudges grow well above the HM noise when we force a transition on a
horizon that is shorter than those observed in the HM model. The true transitions of the HM model take about $40$ days or longer (Figure~\ref{fig:horizon}). At $L=200$, the nudge averaged over the path is below the HM noise (Figure~\ref{fig:horizon}(b,e)). When we shorten the
horizon, the nudge increases, and at $L=10$ it is about $12$ times the HM noise.
The emulator deviation, in contrast, stays between $1.6$ and $10$ at every horizon
(Figure~\ref{fig:horizon}(c,f)). At the shortest horizon, the $B\!\to\!A$ path
also does not enter the target basin before its fixed endpoint.

\clearpage
\section{Discussion}
\label{sec:discussion}

Several elements of this work should transfer to an operational weather or
climate emulator without modification. The method requires the score
of the one-step conditional density $p_\theta(x_{t+1}\mid x_t)$, which is available in
diffusion-based emulators
\cite{price2024gencast,li2024seeds}. The objective is a sum over consecutive pairs of states, so its gradient can also be evaluated in parallel across steps.

Still, we foresee several challenges with transferring OM action
minimization to an operational emulator. Storing a full trajectory needs memory proportional to the state dimension multiplied by the number of checkpoints in time. At operational resolution, the optimization would probably have to run in a reduced subspace or over a low-dimensional forcing. As with any use of an emulator, the physical plausibility of the identified trajectory must also be tested. A path that the emulator scores as probable need not agree with a physics model, and each path should be checked against the governing equations. Here we do this with the statistics defined in Section~\ref{sec:metrics}. At operational scale, the check could use short runs of a physical model between segments of the trajectory, or involve a consistency test based on conserved quantities and budget closures. These last two test only necessary conditions, so they could rule a path out but could not confirm it. Finally,
deterministic emulators \cite{lam2023graphcast,bi2023pangu,pathak2022fourcastnet}
carry no score, so the method cannot be used on them unless we estimate a score from the deterministic trajectories.

\section{Conclusions}
\label{sec:conclusions}

An emulator trained without a class of extreme events is often unable to produce
them. One example is intense tropical cyclones in the operational-scale weather
emulator FourCastNet \cite{sun2024grayswan}. We built a diffusion emulator of
the Holton--Mass stochastic stratospheric model, trained only on days inside the
model's two vortex regimes. None of the emulator's free rollouts is able to transition from one regime to the other. Optimizing the initial condition alone does not reach the target in $200$ days either. Optimizing the whole trajectory by minimizing the Onsager--Machlup action \cite{onsager1953,raja2025} produces gray-swan transitions with this emulator within high-probability reactive density of transitions of the Holton--Mass model. The nudges in the optimized transition trajectories are not larger than a true trajectory's noise in the regimes the emulator was trained, and they are similar to it in the transition region. In the transition region, where it was not trained, the emulator's optimized path  deviates from the Holton--Mass model, so the optimized path is plausible but it is not a perfect trajectory of the model there. The nudges also become much larger than the noise when a transition is forced on a horizon that is much shorter than the true transitions. Onsager--Machlup action minimization can therefore produce physically plausible gray swan events, but the trajectories to these events should be checked against the governing equations whenever they are available.

\section*{Open Research Section}

The code and data that reproduce the figures and tables of this paper are archived on Zenodo \cite{darman2026code} and developed at \url{https://github.com/moeindarman77/om-gray-swans}.

\section*{Conflict of Interest declaration}
The authors declare there are no conflicts of interest for this manuscript.

\acknowledgments
MD performed the research under DA and AC's supervision. AC and MD acknowledge the support from the National Science Foundation (grant 2425667), the Sloan Foundation, and Schmidt Sciences, LLC. DA was supported by the National Science Foundation (RISE-2425898) and the Climate Systems Engineering Institute at the University of Chicago.

\nocite{hutchinson1990}
\bibliography{bibliography}

\clearpage
\setcounter{figure}{0}\setcounter{table}{0}\setcounter{equation}{0}
\renewcommand{\thefigure}{S\arabic{figure}}
\renewcommand{\thetable}{S\arabic{table}}
\renewcommand{\theequation}{S\arabic{equation}}
\makeatletter
\@ifundefined{theHfigure}{}{\renewcommand{\theHfigure}{S\arabic{figure}}}
\@ifundefined{theHtable}{}{\renewcommand{\theHtable}{S\arabic{table}}}
\@ifundefined{theHequation}{}{\renewcommand{\theHequation}{S\arabic{equation}}}
\makeatother

\begin{center}
{\Large\bfseries Supporting Information for\par\vspace{4pt}
``Test-time steering of AI models to out-of-distribution gray-swan extremes''\par}
\end{center}
\vspace{6pt}

\noindent\textbf{Contents of this file}
\begin{enumerate}
\item Text S1 to S9
\item Figures S1 to S4
\item Tables S1 to S5
\end{enumerate}

\noindent\textbf{Introduction}
\label{sec:supp}

Text~S1 measures how far ahead the endpoint of a rollout still responds
to a change in its initial condition (Figure~\ref{fig:S-controllability}).
Text~S2 repeats the initial-condition optimization on targets in the same basin
as the initial condition, where the emulator has training data. In that scenario,  it reduces the endpoint error through the emulator~(Figure~\ref{fig:S-within}).
Texts~S3--S5 give the discretized governing equations (Table~\ref{tab:hm}), the
emulator architecture and training, and the reactive-density estimation.
Text~S6 gives the details of the evaluation statistics of Section~2.6, the distribution of true windows they are compared with, and the
optimizer settings (Tables~\ref{tab:S-inventory} and~\ref{tab:S-decomp}).
Text~S7 examines the divergence and cross terms omitted from the action and the damping $\zeta$
(Table~\ref{tab:S-omterms}). Text~S8 repeats the free-rollout and Onsager--Machlup (OM) experiments
shown in Figure~2 of the main text on five additional, independently generated reference
trajectories (Figure~\ref{fig:S-multiref}, Table~\ref{tab:S-multiref}).
Text~S9 discusses the effect of steering when the score-noise level of the
OM action is varied~(Figure~\ref{fig:S-tauscan}).

\subsection*{Text S1. Sensitivity of the Endpoint to the Initial Condition}
\label{sec:S-controllability}

\begin{figure}[tbp]
  \centering
  \includegraphics[width=0.99\linewidth]{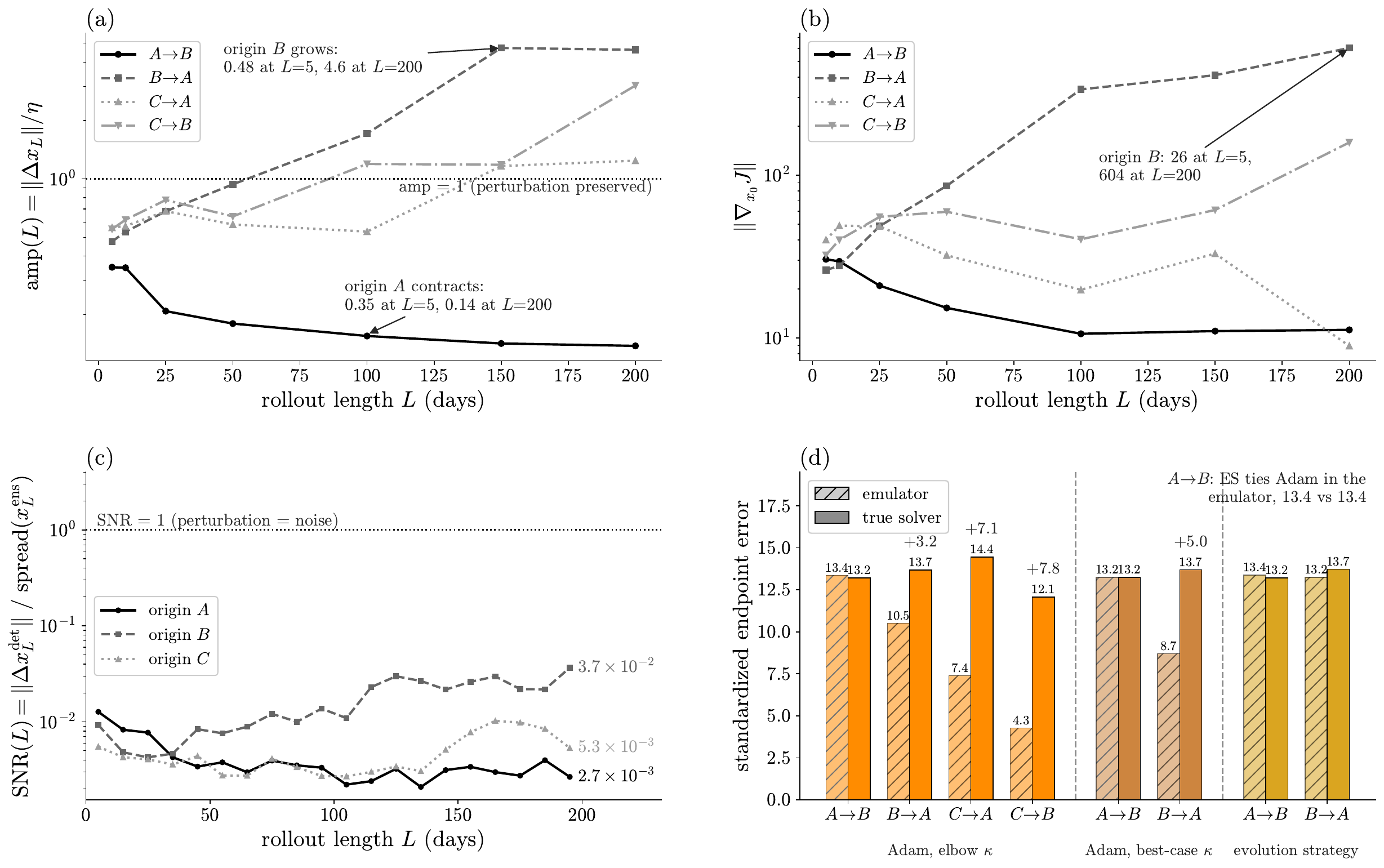}
  \caption{\textbf{Sensitivity of the endpoint to the initial condition, and endpoint error of initial-condition optimization (Text~S1).}
  (a)~Sensitivity $\mathrm{amp}(L)$ of the deterministic predictor's $L$-step
  endpoint to the initial condition (Equation~\ref{eq:amp}), where values near one
  mean a perturbation is preserved. It contracts from the basin-$A$ origin, to
  $0.14$ at $L=200$, and grows from the basin-$B$ origin, to $4.6$.
  (b)~Norm of the endpoint loss gradient with respect to the initial condition,
  $\|\nabla_{x_0}J\|$, against $L$. It shrinks with $\mathrm{amp}(L)$ from the
  basin-$A$ origin and grows from the basin-$B$ origin.
  (c)~Signal-to-noise ratio of Equation~\ref{eq:snr}, the endpoint shift of the
  deterministic predictor caused by an initial-condition perturbation, divided
  by the endpoint spread of the stochastic sampler from the same state. It stays
  one to three orders of magnitude below one for every origin.
  (d)~Standardized endpoint error of initial-condition optimization through the
  emulator (hatched) and in the true solver (solid), at the Pareto-elbow and
  best-case regularization weights and for a derivative-free evolution strategy (ES), all described in Text~S6. The true-solver error is larger than the emulator's for
  $B\!\to\!A$ and both $C$-origin pairs and nearly unchanged for $A\!\to\!B$.
  Neither the Adam optimizer nor the evolution strategy, which never backpropagates, reaches the other basin.}
  \label{fig:S-controllability}
\end{figure}

This section presents empirical evidence as to why initial condition optimization fails, as discussed in Section~1. We compute three quantities at the \emph{unperturbed} initial
condition, as a function of rollout length $L\in\{5,10,25,50,100,150,200\}$.
The first is the norm of the backpropagated gradient $\|\nabla_{x_0}J\|$ of the endpoint
loss $J$ of Equation~5, which measures how quickly it changes relative to a change in initial condition. The second is the \emph{sensitivity}
\begin{equation}
  \mathrm{amp}(L) = \frac{1}{\eta}\;
    \big\langle\,\big\|g_\theta^{(L)}(x_0\!\pm\!\eta\,v) - g_\theta^{(L)}(x_0)\big\|\,\big\rangle_{v},
  \qquad \|v\|=1,\ \eta=0.05,
  \label{eq:amp}
\end{equation}
of the deterministic predictor's $L$-step rollout, averaged over $16$ random
directions. It does not depend on the target end point and only needs forward rollouts. It measures how much a perturbation of the initial condition moves the endpoint after $L$ steps. A value near one means the perturbation keeps roughly its original size (Figure~\ref{fig:S-controllability}(a)). For basin-$A$ initial conditions, the sensitivity decays, and the endpoint decouples from $x_0$. For basin-$B$ and region-$C$ initial conditions, it grows, and from the basin-$B$ initial condition, the gradient also grows~(Figure~\ref{fig:S-controllability}(b)). In both regimes, an
initial-condition-only optimizer is unlikely to reconstruct a transition,
whether it uses gradients or not (Text~S6 and
Figure~\ref{fig:S-controllability}(d)).

The third quantity we compute compares the endpoint shift with the emulator's own variability
(Figure~\ref{fig:S-controllability}(c)). We write
$\Delta x_L^{\rm det}=g_\theta^{(L)}(x_0+\eta v)-g_\theta^{(L)}(x_0)$ for the
endpoint shift of the deterministic predictor and
$\mathrm{spread}(x_L^{\rm ens})$ for the standard deviation of the endpoint over
an ensemble of the stochastic sampler launched from $x_0$ ($32$ members), and compute the signal-to-noise ratio
\begin{equation}
  \mathrm{SNR}(L) = \frac{\|\Delta x_L^{\rm det}\|}{\mathrm{spread}(x_L^{\rm ens})}.
  \label{eq:snr}
\end{equation}
When $\mathrm{SNR}(L)<1$, moving the initial condition changes the endpoint by
less than the spread of the emulator's own ensemble from that same initial
condition. The change the optimizer achieves in the endpoint is then indistinguishable from the emulator's internal variability.

\subsection*{Text S2. Within-Basin Control}
\label{sec:S-within}

\begin{figure}[tbp]
  \centering
  \includegraphics[width=0.99\linewidth]{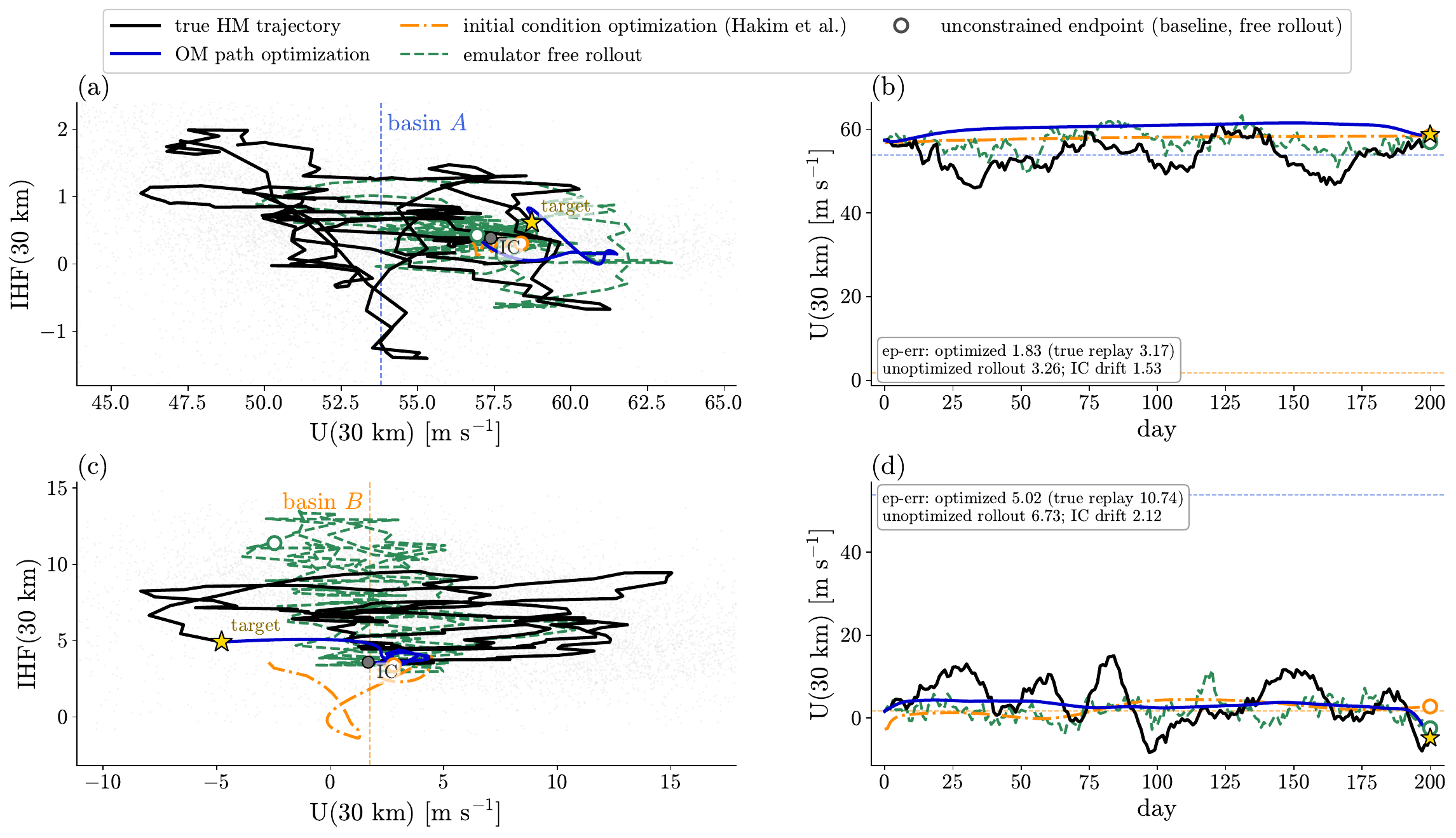}
  \caption{\textbf{Initial-condition optimization, Onsager--Machlup (OM) path optimization and free rollout on targets in the origin basin (Text~S2).}
  Panels (a,b) show $A\!\to\!A$ and panels (c,d) show $B\!\to\!B$, both at
  horizon $L=200$ days through the same frozen emulator used for the
  $A\!\to\!B$ and $B\!\to\!A$ transitions. Panels (a,c) show the $(U,\mathrm{IHF})(30\,\mathrm{km})$
  phase plane of zonal wind and integrated meridional eddy heat flux, with the
  states of the reference trajectory in the background and the basin threshold dashed. Panels
  (b,d) show the corresponding $U(30\,\mathrm{km})$ time series, with both basin
  thresholds dashed. Each row shows the true Holton--Mass trajectory, the OM
  path conditioned on the true in-basin endpoint, initial-condition
  optimization \cite{hakim2026grayswan} with $\kappa=1$, and the emulator's
  free rollout. The shared initial condition (IC, dot) and the true target (star) are marked in the phase panels. The endpoints of the baseline
  and the free rollout are not fixed and are marked by open circles.
  Only the OM path, by construction, and the true trajectory that defines the star end on it. Metric boxes in (b,d) give the baseline's endpoint error through the emulator and in the true solver, the error of the unoptimized rollout, and the initial-condition drift. Through the emulator, the baseline lowers the endpoint error below that of the unoptimized rollout. Integrated in the true solver, the same initial condition
  does not reproduce this improvement.}
  \label{fig:S-within}
\end{figure}

In Section~3.2, we show that initial-condition optimization
\cite{hakim2026grayswan} does not induce $A\!\leftrightarrow\!B$ transitions,
and in Text~S6 and Figure~\ref{fig:S-controllability}(d), we show that the reduction in endpoint error achieved
through the emulator is not reproduced when the same initial condition is
integrated using the true solver, which integrates a state
forward with the Euler--Maruyama scheme of main-text Equation~2 at
$\Delta t_{\rm sim}=0.005$~days and $\Sigma=0$. This leaves open whether the optimizer or our implementation is at fault, and we answer that question with the within-basin steering tests. Here, the targets are
in the \emph{same} basin as the origin, $A\!\to\!A$ and $B\!\to\!B$, at the
same horizon $L=200$ days and through the same emulator. The OM path
conditioned on the same in-basin endpoint and the free rollout are shown for
context. With $\kappa=1$, rather than the elbow value, the same optimization
reduces the endpoint error through a small move of the initial condition
(Figure~\ref{fig:S-within}(a,c)). The endpoint error is $1.83$ ($A\!\to\!A$) and
$5.02$ ($B\!\to\!B$), against $3.26$ and $6.73$ for the unoptimized
deterministic rollout from the same initial condition, with initial-condition
drift $1.53$ and $2.12$ (Figure~\ref{fig:S-within}(b,d), metric boxes). The optimizer and our implementation therefore work where the emulator has training data. Integrating the same optimized initial conditions in the true solver gives endpoint errors of $3.17$ and $10.74$ (Figure~\ref{fig:S-within}(b,d)). Even within a basin, the improvement seen through the emulator is therefore not seen when the true solver is used instead of the emulator. When the target is in the other basin, reaching it also requires a transition the emulator never saw in training. This missing data is a second cause of failure, in addition to the low signal-to-noise ratio of the gradients.

\subsection*{Text S3. Governing Equations of the Stochastic Holton--Mass Model}
\label{sec:S-hmeqs}

The equations below are Equations~3a, 3b and~9 of \citeA{finkel2023datadriven},
with the parameter values and numerical implementation of
\citeA{finkel2023short}. In nondimensional form, with $z$ in units of the scale
height $H$, the zonal-mean zonal wind $U(z,t)$ and the complex wave
streamfunction amplitude $\Psi(z,t)=X+\mathrm{i}Y$ satisfy
\begin{align}
  \frac{2}{(\varepsilon\ell)^2}\,\partial_t\Big[\mathcal{G}^2\beta
     + \varepsilon\big(\mathcal{G}^2\ell^2U + U_z - U_{zz}\big)\Big]
  &= \frac{2}{\varepsilon\ell^2}\,e^{z}\,\partial_z\Big[e^{-z}\alpha\,
       \partial_z\big(U-U^R\big)\Big]
     + k\,e^{z}\,\mathrm{Im}\big(\Psi^{*}\Psi_{zz}\big),
  \label{eq:mean}\\
  \big(\partial_t + \mathrm{i}k\varepsilon U\big)
     \Big[-\mathcal{G}^2\big(k^2+\ell^2\big) - \tfrac14 + \partial_z^2\Big]\Psi
  &+ \mathrm{i}k\Psi\Big[\mathcal{G}^2\beta
     + \varepsilon\big(\mathcal{G}^2\ell^2U + U_z - U_{zz}\big)\Big]
  \nonumber\\
  &= -\big(\partial_z - \tfrac12\big)\Big[\alpha\big(\partial_z + \tfrac12\big)\Psi\Big],
  \label{eq:wave}
\end{align}
with boundary conditions $U(0)=U^R(0)$, $U_z(z_{\rm top})=U^R_z(z_{\rm top})$,
$\Psi(0)=gh/f_0$ and $\Psi(z_{\rm top})=0$. Subscripts $z$ denote vertical
derivatives. Here $\mathcal{G}^2=H^2N^2/(f_0^2L^2)$, where $f_0$ is the
Coriolis parameter at $60^\circ$N and $\beta$ its meridional gradient. The
zonal and meridional wavenumbers are $k=s_x/(a\cos60^\circ)$ and
$\ell=s_y/a$, and $\varepsilon=8/(3\pi)$ is the projection constant of the
wave--mean-flow coupling. The radiative-equilibrium wind is
$U^R(z)=10~\mathrm{m\,s^{-1}}+(\gamma/1000)\,z$ for $z$ in meters, and the
Newtonian cooling rate is
$\alpha(z)=\big[1.5+\tanh\!\big((z-25~\mathrm{km})/7~\mathrm{km}\big)\big]\times
10^{-6}~\mathrm{s^{-1}}$. Surface topography of height $h$ forces the planetary
wave through the lower boundary condition on $\Psi$. Solving
Equations~\ref{eq:mean} and~\ref{eq:wave} for $\partial_tU$ and
$\partial_t\Psi$ on the $25$ interior levels gives the drift $f(x)$ of
main-text Equation~1. Lengths and times are scaled by $L$ and $T$, and all values
are listed in Table~\ref{tab:hm}.

The diffusion matrix $\Sigma\in\mathbb{R}^{75\times3}$ in Equation~1 is
that of Equation~9 of \citeA{finkel2023datadriven}. It projects a
three-dimensional Wiener process onto the three largest-scale half-integer
vertical modes of the zonal wind, and its only nonzero entries are
\[
  \Sigma_{2N_z'+j,\,m}=\sigma_U\,\sin\!\Big(\big(m+\tfrac12\big)\pi\,
     \frac{z_j}{z_{\rm top}}\Big),
  \qquad m=0,1,2,\quad j=1,\dots,N_z',
\]
with $N_z'=25$ interior levels and noise amplitude $\sigma_U$
(Table~\ref{tab:hm}).

\begin{table}[t]
  \centering
  \caption{Physical parameters of the stochastic Holton--Mass model.}
  \label{tab:hm}
  \begin{tabular}{lll}
    \toprule
    Symbol & Meaning & Value \\
    \midrule
    $s_x,\,s_y$       & integer zonal and meridional wavenumbers & $2,\ 3$ \\
    $a$               & Earth's radius                     & $6370$~km \\
    $\phi_0$          & central latitude                   & $60^\circ$N \\
    $z_{\rm top}$     & domain top above the tropopause ($z=0$) & $70$~km \\
    $H$               & density scale height               & $7$~km \\
    --                & vertical levels                    & $27$, of which $25$ interior \\
    $N^2$             & buoyancy frequency squared         & $4\times10^{-4}$~s$^{-2}$ \\
    $U^R(0),\,\gamma$ & radiative wind at $z=0$, shear     & $10$~m\,s$^{-1}$, $1.5$~m\,s$^{-1}$\,km$^{-1}$ \\
    $h$               & topographic height (control parameter) & $38.5$~m \\
    $\varepsilon$     & wave--mean-flow projection constant & $8/(3\pi)$ \\
    $L,\,T$           & nondimensional length, time scales & $2.5\times10^{5}$~m, $1$~day \\
    $\Delta t_{\rm sim}$ & integration step                & $0.005$~days \\
    $\sigma_U$        & noise amplitude on $U$             & $1$~m\,s$^{-1}$\,day$^{-1/2}$ \\
    \bottomrule
  \end{tabular}
\end{table}

\subsection*{Text S4. Emulator Architecture, Training, and Preconditioning}
\label{sec:S-edm}

The conditional denoiser in Section~2.3 follows the elucidated diffusion model (EDM)
parameterization of \citeA{karras2022edm}. It predicts the clean next state
from a noised input at noise level $\tau$, conditioned on the current state
$c=x_t$,
\begin{equation}
  \mathcal{D}_\theta(x;\tau,c) = c_{\rm skip}(\tau)\,x
    + c_{\rm out}(\tau)\,N_\theta\!\big(c_{\rm in}(\tau)\,x,\;c_{\rm noise}(\tau),\;c\big),
  \label{eq:precond}
\end{equation}
with $c_{\rm skip}=\sigma_d^2/(\tau^2+\sigma_d^2)$, $c_{\rm
out}=\tau\sigma_d/\sqrt{\tau^2+\sigma_d^2}$, $c_{\rm
in}=1/\sqrt{\tau^2+\sigma_d^2}$, $c_{\rm noise}=\tfrac14\ln\tau$, and data
scale $\sigma_d=0.5$. The network $N_\theta$ is a residual multilayer
perceptron. The scaled input $c_{\rm in}x\in\mathbb{R}^{75}$, a $64$-dimensional
random-Fourier embedding of $c_{\rm noise}$ and the condition
$c\in\mathbb{R}^{75}$ are concatenated, projected to width $512$ and passed
through a SiLU activation function. Six residual blocks are connected to this, each mapping $h$ to
$\mathrm{SiLU}\big(h+A_2\,\mathrm{SiLU}(A_1h)\big)$ with affine maps $A_1$ and
$A_2$ of width $512$. A final linear layer projects back to
$\mathbb{R}^{75}$.

We train by denoising score matching \cite{vincent2011,song2021sde} with the
EDM weighting,
\begin{equation}
  \mathcal{L}(\theta) =
  \mathbb{E}_{(x_t,x_{t+1})}\,
  \mathbb{E}_{\tau,\,\epsilon}
  \Big[\lambda(\tau)\,
    \big\|\mathcal{D}_\theta(x_{t+1}+\tau\epsilon;\,\tau,\,x_t) - x_{t+1}\big\|^2\Big],
  \label{eq:edmloss}
\end{equation}
with $\lambda(\tau)=(\tau^2+\sigma_d^2)/(\tau\sigma_d)^2$,
$\epsilon\sim\mathcal{N}(0,I)$, and noise levels drawn as $\ln\tau\sim
\mathcal{N}(P_{\rm mean},P_{\rm std}^2)$ with $P_{\rm mean}=-1.2$, $P_{\rm
std}=1.2$. Optimization uses Adam \cite{kingma2015adam} with learning rate
$10^{-4}$ and batch size $512$, for $1500$ epochs, with a
\texttt{ReduceLROnPlateau} schedule at patience $30$, factor $0.5$, and floor
$10^{-6}$.

\noindent\textbf{Score, Predictor, and Free Rollouts.}
The conditional score is recovered from the denoiser by Tweedie's formula
\cite{efron2011},
\begin{equation}
  s_\theta(x_{t+1}\mid x_t) = \frac{\mathcal{D}_\theta(x_{t+1};\,\tau,\,x_t) - x_{t+1}}{\tau^2},
  \label{eq:score}
\end{equation}
evaluated at a fixed noise level $\tau$, set to $0.5$ in the OM action (Text~S9). The deterministic one-step
predictor is $g_\theta(x_t)=\mathcal{D}_\theta(x_t;\tau_{\rm pred},x_t)$ with $\tau_{\rm
pred}=0.05$, iterated autoregressively. It is not the mean of
$p_\theta(\cdot\mid x_t)$. At this noise level the preconditioning weights the
current state by $0.99$, so the predictor stays close to $x_t$. The emulator's
mean forecast as shown in Section~2.6 and Text~S6 is instead the average of the
stochastic sampler's draws.
The predictor defines the differentiable rollout that the baseline in Section~2.5 optimizes through. The stochastic
sampler draws $x_{t+1}\sim p_\theta(\cdot\mid x_t)$ with a $10$-step Heun
probability-flow ordinary differential equation over log-spaced noise levels
from $\tau=80$ to $0.002$.

\subsection*{Text S5. Estimation of the Reactive-Density Backdrop}
\label{sec:S-reactdens}

The reactive density in Equation~8 shades the phase-plane panels in Figure~2 and Figure~\ref{fig:S-multiref}, with arrows for the reactive
current. Both are estimated from the $50{,}000$-day control run by ergodic
averaging, with the definitions of \citeA{finkel2023datadriven}, on a fixed
$40\times40$ grid over $(U,\mathrm{IHF})(30\,\mathrm{km})$. Here $\pi$ is the
normalized two-dimensional histogram of all states. The forward committor
$q_B^+$ is the binned fraction of states whose trajectory next enters
basin~$B$ rather than basin~$A$. The backward committor $q_A^-$ is the
binned fraction whose trajectory last came from basin~$A$ rather than
basin~$B$. Both committor fields are smoothed with a Gaussian kernel of standard deviation one grid cell and reset to their boundary values inside the basins. Their product with $\pi$ is smoothed again with a kernel of standard deviation $0.7$ grid cells, and cells with fewer than $8$ samples are masked. The
resulting $\pi_{AB}$ is drawn as filled log-spaced contours with one colorbar
per figure.

The arrows give the direction of the \emph{reactive current} $\mathbf{J}_{AB}$
\cite<Equations~20--21 of>[]{finkel2023datadriven}. Reactive trajectories are those
that leave the origin basin and reach the target basin. The leading term
$\pi\,q_A^-q_B^+\,\mathbf{v}$ of the current is estimated from their mean
velocity in $(U,\mathrm{IHF})$ on a coarser $18\times18$ grid, smoothed, and
drawn only in cells whose reactive-trajectory count is at least $3.5\%$ of the
largest count.

Our estimate differs from that of \citeA{finkel2023datadriven} in three ways.
(i)~We estimate the committors directly in the two-dimensional
$(U,\mathrm{IHF})$ plane, as conditional expectations over that projection.
\citeA{finkel2023datadriven} instead solve for the committor in the full
$75$-dimensional state space and then project the density. Our estimate is therefore valid only to the extent that $(U,\mathrm{IHF})$ describes how far a transition has progressed. If the transition also depends on directions outside this plane, our committor is the $\pi$-weighted average of the full committor over all states with the same $(U,\mathrm{IHF})$.
(ii)~We use the ergodic estimator on one $50{,}000$-day run
rather than the Galerkin approximation on $3\times10^5$ short trajectories, so
convergence rests on the run's $28$ $A\!\to\!B$ and $27$ $B\!\to\!A$
transitions. The backdrop is therefore used only to show where the transitions
pass, and no quantitative conclusion is drawn from its values. (iii)~The
current keeps only the leading $\pi q_A^- q_B^+\mathbf{v}$ term of
Equation~21 in \citeA{finkel2023datadriven}, dropping the diffusion-gradient term, and is drawn as unit-direction
rather than magnitude-scaled arrows.

\subsection*{Text S6. Evaluation Metrics and Optimizer Settings}
\label{sec:S-metrics}

\noindent\textbf{Evaluation Statistics and the Distribution of True Windows.}
In Section~2.6,  we define the residual $r_i$, the emulator nudge
$n_i$ and the emulator deviation $e_i$ in Equation~6, and the three statistics
$R$, $N$ and $E$ in Equation~7. This section discusses the details of those terms. As in the main text, we compare each statistic with the values of the residual over every window of $L$ consecutive days in the control run, which we call \emph{true windows}. The true solver $F$ integrates a state
forward one day with the Euler--Maruyama scheme of main-text Equation~2 at
$\Delta t_{\rm sim}=0.005$~days and $\Sigma=0$. All vectors are in
standardized units, that is, each state variable minus its mean, divided by its standard deviation $\sigma_x$, both taken over the reference trajectory. The norm is the
Euclidean norm over the $75$ state variables.

The reference level $T_{\rm ref}$ is the median over the true windows of the
window-mean squared residual, $\tfrac{1}{L}\sum_i\|r_i\|^2$. Along a true
trajectory, the residual is the displacement that the model noise produces in
one day. The statistic $R$ therefore compares the residual of a path with the
noise of the HM model, and a true trajectory gives a value of about $1$.

The emulator's mean forecast $\mathbb{E}_{p_\theta}[x_{i+1}\mid x_i]$ in
main-text Equation~6 is estimated at every state of a path as the mean of $256$
draws of the stochastic sampler, with $\theta$ fixed. The bias that the finite
number of draws leaves in the squared norms of the nudge and the deviation is
subtracted using the sample covariance of the draws. The true conditional mean,
estimated from the same number of realizations of the stochastic model, differs
from $F(x_i)$ by a negligible amount. The emulator
deviation is therefore also the emulator's error against the true conditional
mean.

At $L=200$ the $50{,}000$-day control run gives $49{,}800$ true windows, scored from one batched one-day integration of all $49{,}999$ states. The figures shade the 16th to 84th percentile range of their residual. At $L=200$, the residual of true windows is concentrated near one and is nearly the same for windows with and without a transition. A single reference level can therefore be used for every ordered pair. Table~\ref{tab:S-multiref} gives the 99th percentile of this distribution for each reference trajectory of Text~S8. The distribution also depends on $L$, because a shorter window averages over fewer steps (gray band in Figure~4 of the main text).

Table~\ref{tab:S-inventory} lists the three statistics for each class of path in
this paper. The residual of the linear interpolation, which connects the endpoints by construction, is above the residual of the optimized path between the same
endpoints in every case. The learned score therefore brings an
optimized path closer to the dynamics.

\begin{table}[t]
  \centering
  \caption{\textbf{Residual, emulator nudge and emulator deviation for each class of path in this paper (Text~S6).} $R$, $N$ and $E$ are the three statistics of Equation~7 of the main text, averaged over the $200$ days of a path. Each of them is normalized so that a true trajectory of the HM model has a residual of about $1$. The 99th percentile of the residual over all $200$-day windows of the control run is $1.29$. The nudge and the deviation are not listed for the true trajectories, because along a true transition both are large and cancel each other (Table~\ref{tab:S-decomp}). The last column shows whether every path of the class reaches its target. The linear interpolation joins the two endpoints of the $A\!\to\!B$ and $B\!\to\!A$ paths and is where the OM optimization starts.}
  \label{tab:S-inventory}
  \begin{tabular}{lccccc}
    \toprule
    class & paths & residual $R$ & nudge $N$ & deviation $E$ & reaches target \\
    \midrule
    true trajectories & 12 & 0.92--1.12 & -- & -- & yes \\
    OM fixed endpoint, $A\to B$ & 3 & 2.58--4.22 & 0.48--0.87 & 2.84--4.97 & yes \\
    OM fixed endpoint, $B\to A$ & 3 & 2.17--3.52 & 0.59--0.88 & 2.52--4.29 & yes \\
    OM fixed endpoint, $C$ origins & 6 & 0.05--3.26 & 0.04--0.86 & 0.02--3.51 & yes \\
    linear interpolation & 6 & 3.16--23.02 & 7.72--14.49 & 7.24--17.10 & yes \\
    initial-condition optimization & 2 & 0.00--11.56 & 0.01--9.16 & 0.01--3.12 & no \\
    free stochastic rollout & 6 & 1.34--8.03 & 1.29--2.35 & 0.06--5.65 & no \\
    \bottomrule
  \end{tabular}
\end{table}

\noindent\textbf{Emulator Deviation or Optimizer Freedom.}
Along an OM path, the optimizer chooses the next state, so a
large residual has two possible sources. The emulator may predict
poorly at the states the path visits, or the optimizer may depart from what the
emulator predicts. Equation~6  separates the two, and
Table~\ref{tab:S-decomp} gives both terms, together with their cross term, for the two paths shown in
Figure~2. Inside basins $A$ and $B$, all three quantities are below the HM noise
level. In region $C$, the emulator deviation is larger than the residual,
the nudge is about a fifth of the deviation or less, and the cross term is negative. The
optimized path therefore follows the emulator into a region where the emulator
is wrong (Figure~3 of the main text). Along the true transitions from the same initial
conditions, both terms are more than an order of magnitude larger than the residual and
cancel each other, so the emulator deviation at the true states cannot be read from the
residual there.

\begin{table}[t]
  \centering
  \caption{\textbf{Residual along the Onsager--Machlup (OM) paths of main-text Figure~2, split into the emulator nudge, the emulator deviation and their cross term, by region (Text~S6).}
  The residual $R$, the emulator nudge $N$ and the emulator deviation $E$ of
  main-text Equation~7 are averaged over the days each path resides in a
  region. The cross term is $X=R-N-E$, which is twice the mean inner product
  of the nudge and the deviation in the same units. The four columns therefore
  satisfy $R=N+E+X$ up to rounding. All of them use the units of $R$, in which
  a true trajectory has a residual of about $1$. In region~$C$ the emulator
  deviation is larger than the residual, the nudge is much smaller, and the
  cross term is negative, which means that the nudge points partly against the
  emulator deviation. The last two rows give the same quantities evaluated for the emulator along the
  true transitions of the HM model from the same initial conditions, where the nudge and the
  deviation are both large and cancel each other. The emulator's mean forecast
  averages $256$ draws per state, and the bias this leaves in the squared
  norms is subtracted.}
  \label{tab:S-decomp}
  \begin{tabular}{llccccc}
    \toprule
    path & region & days & residual $R$ & nudge $N$ & deviation $E$ & cross term $X$ \\
    \midrule
    OM $A\!\to\!B$     & basin $A$ & 58 & 0.04 & 0.03 & 0.01 & $-0.01$ \\
                       & basin $B$ & 47 & 0.28 & 0.16 & 0.12 & $0.00$ \\
                       & region $C$ & 95 & 5.26 & 0.92 & 5.91 & $-1.56$ \\
    OM $B\!\to\!A$     & basin $A$ & 45 & 0.06 & 0.05 & 0.02 & $0.00$ \\
                       & basin $B$ & 66 & 0.17 & 0.09 & 0.09 & $-0.01$ \\
                       & region $C$ & 89 & 7.75 & 1.90 & 9.56 & $-3.72$ \\
    true $A\!\to\!B$ & region $C$ & 107 & 1.05 & 40.2 & 38.9 & $-78.1$ \\
    true $B\!\to\!A$ & region $C$ & 121 & 1.10 & 30.6 & 29.3 & $-58.8$ \\
    \bottomrule
  \end{tabular}
\end{table}

We also report, for each method, the initial-condition drift
$\|x_0^{\rm opt}-x_0\|$ and the endpoint error $\|x_L-x_{\rm tgt}\|$. Both vanish by
construction for OM, because the endpoints are imposed as boundary
conditions. Whether a path \emph{reaches its target} is decided on its basin
labels. For a fixed-endpoint OM path, the interior must enter the target basin
before the fixed final state. Free rollouts and initial-condition baselines need some state
in the target basin.

\noindent\textbf{True-Solver Validation.}
Both optimizers of main-text Sections~2.4 and~2.5 run through the emulator. An
initial condition optimized this way can lower the emulator loss without the
gain carrying over to the true solver. We therefore integrate each reported
initial condition in the true solver of main-text Equation~2 for $L=200$ days.
The validated initial conditions are the baseline's $x_0^{\rm opt}$ at the
Pareto elbow and at the best-case $\kappa$, the evolution-strategy $x_0^{\rm opt}$, and the
unperturbed initial condition used by OM. The deterministic integration at
$\Sigma=0$ gives the true endpoint error of Figure~\ref{fig:S-controllability}(d).
The gap between the emulator and true endpoint errors measures how far an
optimized initial condition exploits emulator error
(Figure~\ref{fig:S-controllability}(d), hatched versus solid bars). The
signal-to-noise ratio of Equation~\ref{eq:snr} uses a separate $32$-member
ensemble of the stochastic sampler (Text~S1).

At the elbow $\kappa$ the baseline's standardized endpoint error is $13.4$
($A\!\to\!B$) and $10.5$ ($B\!\to\!A$). Integrating the same initial
conditions in the true solver raises it by $3.2$ ($B\!\to\!A$), $7.1$
($C\!\to\!A$) and $7.8$ ($C\!\to\!B$), and it also rises for $B\!\to\!A$ at
the best-case $\kappa$. The $A\!\to\!B$ true-solver error is $13.2$,
against $13.4$ in the emulator. Figure~\ref{fig:S-controllability}(d) shows all
of these together with the evolution strategy.

OM fixes its endpoints, so it has no endpoint error to validate. Its
true-solver check is the residual of main-text Section~2.6, applied
to every one-day step of the path. Because OM scores paths with the emulator's
score at a fixed noise level $\tau$, we also sweep $\tau$ and report the
residual of the resulting paths (Text~S9 and Figure~\ref{fig:S-tauscan}).

\noindent\textbf{Optimizer Settings.}
Full-state OM uses L-BFGS at learning rate $5\times10^{-3}$, with up to $20$
inner iterations per step under a strong-Wolfe line search and history size
$10$, for $100$ outer iterations, initialized by linear interpolation between
the fixed endpoints. The initial-condition baseline uses Adam at learning rate
$10^{-3}$ for $1000$ iterations, with gradient-norm clipping at $1$ and a
\texttt{ReduceLROnPlateau} schedule at patience $50$, factor $0.5$ and floor
$10^{-6}$. The $\kappa$ sweep of main-text Section~2.5 runs over
$[10^{-2},10^{3}]$ in $20$ logarithmic steps. The elbow rule normalizes both
axes to $[0,1]$ and takes the sweep point of maximum perpendicular distance from
the chord joining the two extreme-$\kappa$ endpoints. The OM divergence
term $\tfrac{D\Delta t}{\zeta}\sum_i \nabla\!\cdot s_\theta$ of
\citeA{raja2025} can be estimated with a Hutchinson trace estimator
\cite{hutchinson1990} using $10$ random probes. It is implemented but disabled in
all runs, and at $d=75$ it adds $\mathcal{O}(10)$ backward passes per step.
Text~S7 and Table~\ref{tab:S-omterms} report the effect of including it.

\noindent\textbf{Reproducibility and Initial-Condition Selection.}
All main-text experiments use a single trajectory and one global random seed,
which sets the integration, the training, the initial-condition sampling, the
rollout noise and the optimizer initialization.

For each ordered basin pair we scan the reference trajectory for indices $t$
with $\text{label}(x_t)=\text{origin}$ and
$\text{label}(x_{t+L})=\text{target}$ at $L=200$. Initial conditions are
sampled with a seeded generator and a minimum separation of $200$ steps, so
they do not cluster around one event. The four ordered pairs are $A\!\to\!B$,
$B\!\to\!A$, $C\!\to\!A$ and $C\!\to\!B$. The two $C$-origin pairs are
\emph{relaxation-dominated}. From region $C$ the true dynamics fall into $A$
or $B$ on their own, so reaching the target from $C$ does not demonstrate
initial-condition control. The tests that isolate initial-condition control
are $A\!\to\!B$ and $B\!\to\!A$, and the $C$-origin pairs are kept in the
figures with that flag.

\subsection*{Text S7. The Omitted Divergence and Cross Terms, and the Damping $\zeta$}

Equation~4 drops two terms of the OM action of \citeA{raja2025} -- the
divergence term and the cross term. Including the divergence term in the
objective makes the paths cross the intermediate region in a few days and
depart from the governing equations much more than any other path in this
paper (Table~\ref{tab:S-omterms}). The cross term does not reduce to a constant
for a conditional score, so dropping it changes the objective. With the cross
term included, the re-optimized paths in Figure~2 move by much more
than repeated optimizations differ from one another. Their residual, however, changes by less than a
fifth (Table~\ref{tab:S-omterms}). The reported paths are therefore minimizers
of the truncated action, and we treat the truncation as the definition of the
objective rather than as an approximation with small error. With fixed
endpoints and the divergence term dropped, the parameter $D$ is an overall scale irrelevant
to the optimized path. A scan of the damping $\zeta$ over $0.25$--$4$ shifts
the interior of the paths. The mean squared one-day residual against the true solver stays nearly unchanged up to $\zeta=1$ and rises at larger $\zeta$ (not shown). The adopted $\zeta=1$ is therefore at the upper end of the flat region. The physical diffusion $\Sigma$ acts along only three directions, so no single scalar $\zeta$ can reproduce it. The value $\zeta=1$ is therefore a tuning choice and is not derived from the physics.

\begin{table}[t]
  \centering
  \caption{\textbf{The divergence and cross terms omitted from Equation~4 of the main text, evaluated on the two paths of Figure~2 of the main text (Text~S7).} Each path is re-optimized three times, with Equation~4 alone, with the cross term added back and with the divergence term added. Each result is scored with the residual $R$ of Equation~7 of the main text against the HM model's numerical solver. The shift is the largest distance, in standardized units, between a re-optimized path and the re-run of Equation~4. The re-run itself differs from the main-text path by at most $0.60$ ($A\!\to\!B$) and $0.32$ ($B\!\to\!A$), which sets the optimizer's run-to-run spread. Adding the cross term moves the path beyond that spread but changes the residual by less than a fifth. Adding the divergence term makes the paths cross region~$C$ in $3$ to $4$ days, with a residual far above that of any other path in this paper. The 99th percentile of the residual over all $200$-day windows of the control run is $1.29$.}
  \label{tab:S-omterms}
  \begin{tabular}{llccc}
    \toprule
    path & objective & residual $R$ & days in region $C$ & shift \\
    \midrule
    $A\!\to\!B$ & Equation~4, re-run & 2.64 & 104 & -- \\
     & with the cross term & 2.50 & 92 & 6.2 \\
     & with the divergence term & 690 & 4 & 24.0 \\
    $B\!\to\!A$ & Equation~4, re-run & 3.53 & 89 & -- \\
     & with the cross term & 4.19 & 116 & 10.0 \\
     & with the divergence term & 746 & 3 & 24.5 \\
    \bottomrule
  \end{tabular}
\end{table}

\subsection*{Text S8. Dependence on the Reference Trajectory and Random Seed}
\label{sec:S-multiref}

In the  main text, we derive the results from one $50{,}000$-day reference trajectory
and one global seed (Section~2.1). To test whether any conclusion
depends on that realization, we repeated the free-rollout and OM experiments of main-text Figure~2 end-to-end on five additional seeds. Every stage
was regenerated independently for each seed. A fresh $50{,}000$-day
Euler--Maruyama reference trajectory carries a new noise realization under
identical model parameters and initial state. Basin and transition labeling,
the one-step training set without transitions, and its normalization statistics follow the
main-text rules. The emulator is retrained from scratch with identical
architecture and training protocol but seed-specific initialization and batch
order, and three initial conditions per ordered pair are drawn under the same
scan and minimum-separation rules with a seed-specific generator. Free rollouts and the OM optimization then ran with the
hyperparameters of the main text. As a check, rerunning the original seed through the same code reproduces the main-text initial conditions.

\begin{figure}[tbp]
  \centering
  \includegraphics[width=0.98\linewidth]{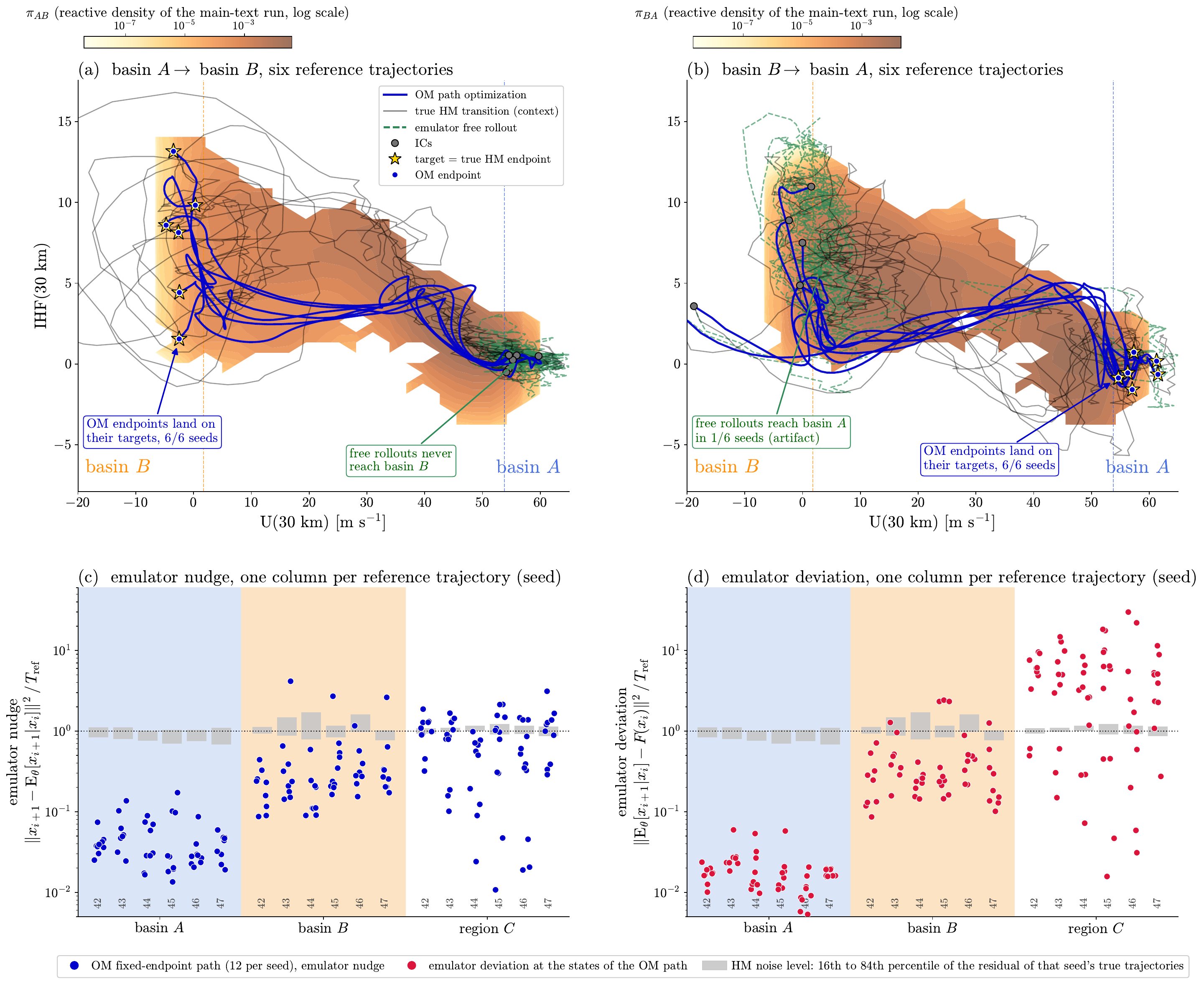}
  \caption{\textbf{The free-rollout and Onsager--Machlup (OM) experiments on six independently generated reference trajectories (Text~S8).}
  Each reference trajectory is a separate $50{,}000$-day integration of the
  Holton--Mass (HM) model under a different noise seed, with its own training
  set without transitions and its own retrained emulator.
  (a)~$A\!\to\!B$ and (b)~$B\!\to\!A$ in the $(U,\mathrm{IHF})(30\,\mathrm{km})$
  phase plane of zonal wind and integrated meridional eddy heat flux, for one
  initial condition per reference trajectory and direction, with the OM path
  optimized through each trajectory's own emulator, the true HM transition for
  context and the emulator's free rollout from the same initial condition. The
  shading is the projected reactive density of main-text Equation~8 for the
  main-text reference trajectory only. By construction, every OM path ends on
  its target, the true day-$200$ state. Of the free rollouts shown, only one,
  from basin~$B$ at seed~$44$, reaches the other basin. Its crossing is far
  faster than any true transition and takes daily steps in $U$ several times
  larger (Text~S8).
  (c)~Emulator nudge $N$ and (d)~emulator deviation $E$ of main-text
  Equation~7 for the twelve OM paths of each reference trajectory, averaged
  over the days a path resides in basin $A$, basin $B$ or region $C$. Each
  column of markers is one reference trajectory, labelled by its seed, and
  seed $42$ is the main-text trajectory. Both statistics are normalized by the
  residual of that trajectory's own true windows. The gray bar behind each
  column is the 16th to 84th percentile range of the residual of that
  trajectory's true trajectories in the region, which is the HM noise level,
  and the dotted line marks $1$. In (c), the nudges are far below the HM noise
  in basin $A$ and below it in basin $B$ for all but four paths of the
  additional trajectories, the largest of which is about four times the HM
  noise. In (d), the emulator deviation is small in the basins and reaches up
  to $30$ in region $C$.}
  \label{fig:S-multiref}
\end{figure}

The five new reference trajectories carry $22$ to $28$ transitions per direction
and training sets without transitions of $18{,}018$ to $19{,}548$ pairs
(Table~\ref{tab:S-multiref}). Both halves of the main-text result hold across the realizations. First, the free rollouts from basin $A$ still do not transition, and those from basin $B$ rarely do. None of the eighteen free rollouts
started in basin $A$ over the six seeds reaches basin $B$ within the $200$-day horizon, although every initial condition is by
construction at most $200$ days before a true transition. From
basin $B$ two of the eighteen free rollouts reach $A$, both under the same retrained emulator
(Table~\ref{tab:S-multiref}, last column). The $C$-origin pairs are
relaxation-dominated (Text~S6) and are excluded from that count.  Second, the OM paths again reach their targets. All $72$ optimized paths connect
their endpoints, which the optimization imposes as boundary conditions, and $71$ enter the target basin strictly before the fixed final state (Table~\ref{tab:S-multiref}). The
exception is seed $46$, $C\!\to\!B$. Its interior stays outside $B$, and only its
fixed endpoint lies inside. The pattern of main-text Figure~3
reproduces at every seed (Figure~\ref{fig:S-multiref}(c,d) and
Table~\ref{tab:S-multiref}). Inside basin $A$, the emulator nudges are far below
the HM noise on all six trajectories. Inside basin $B$, they are below the HM
noise for all but four of the $45$ paths of the five additional trajectories,
and the largest of these four is about four times the HM noise. In region
$C$, the nudges scatter around the HM noise on every trajectory. The emulator
deviation is small inside the basins and large in region $C$ on all six
trajectories, where it reaches up to $30$ times the HM noise. The residual of
every true trajectory stays close to $1$. Figure~\ref{fig:S-multiref}(a,b) shows one OM path per reference
trajectory and direction in the $(U,\mathrm{IHF})$ plane.

The two escapes are emulator artifacts rather than discovered transitions.
They cross region~$C$ much faster than any of the true $B\!\to\!A$ transitions
of the same reference trajectory, and faster than the true trajectories from
the same two initial conditions. Over the crossing, their one-day changes in
$U(30\,\mathrm{km})$ are several times larger than any in a true transition
(not shown). Steps that large are very unlikely under the model noise.

The initial-condition baseline was not repeated. The baseline's failure does not come from the optimizer (Texts~S1 and~S2), and its $\kappa$ sweep dominates
the cost of the original experiment.

\begin{table}[t]
  \centering
  \caption{\textbf{The free-rollout and OM experiments on six independently generated reference trajectories (Text~S8).} Each row is an independent $50{,}000$-day Holton--Mass reference trajectory, with its own emulator trained without transitions and its own initial conditions. The starred row is the main-text reference trajectory. $N_{A\to B}$ and $N_{B\to A}$ count the $A\!\to\!B$ and $B\!\to\!A$ transitions in that trajectory. The $N$ columns give the range of the emulator nudge of Equation~7 of the main text over the three initial conditions of each ordered pair, averaged over the $200$ days of each path. The $E$ and $R$ columns give the range of the emulator deviation and of the residual over all twelve OM paths. All three are normalized by the residual of that trajectory's own true windows, and the next column gives the 99th percentile of the residual over those windows. ``OM enters target'' counts the OM paths whose interior enters the target basin before the fixed endpoint. The last column counts the free rollouts from the $A\!\to\!B$ and $B\!\to\!A$ pairs, six per row, that reach the target basin within $200$ days.}
  \label{tab:S-multiref}
  \resizebox{\textwidth}{!}{%
  \begin{tabular}{lccccccccccc}
    \toprule
    seed & $N_{A\to B}$ & $N_{B\to A}$ & training pairs & $N^{\rm OM}_{A\to B}$ & $N^{\rm OM}_{B\to A}$ & $N^{\rm OM}_{C\to\cdot}$ & $E^{\rm OM}$ & $R^{\rm OM}$ & $R$ p99, true windows & OM enters target & free rollouts reaching target \\
    \midrule
    42$^{*}$ & 28 & 27 & 19,191 & 0.48--0.87 & 0.59--0.88 & 0.04--0.86 & 0.02--4.97 & 0.05--4.22 & 1.29 & 12/12 & 0/6 \\
    43 & 28 & 27 & 18,362 & 0.72--1.80 & 0.58--0.70 & 0.05--0.76 & 0.04--8.26 & 0.09--10.22 & 1.27 & 12/12 & 0/6 \\
    44 & 22 & 22 & 18,018 & 0.35--0.61 & 0.29--0.32 & 0.03--0.36 & 0.02--3.70 & 0.05--4.09 & 1.28 & 12/12 & 2/6 \\
    45 & 23 & 23 & 19,258 & 0.71--1.18 & 0.63--1.11 & 0.02--1.40 & 0.01--11.27 & 0.03--12.40 & 1.30 & 12/12 & 0/6 \\
    46 & 26 & 26 & 18,681 & 0.49--0.82 & 0.39--0.96 & 0.02--0.36 & 0.01--16.06 & 0.04--16.33 & 1.30 & 11/12 & 0/6 \\
    47 & 25 & 25 & 19,548 & 0.84--1.07 & 0.66--0.88 & 0.05--1.45 & 0.02--7.24 & 0.06--8.11 & 1.28 & 12/12 & 0/6 \\
    \bottomrule
  \end{tabular}}
\end{table}

\subsection*{Text S9. Dependence on the Score-Noise Level}
\label{sec:S-tau}

\begin{figure}[tbp]
  \centering
  \includegraphics[width=0.62\linewidth]{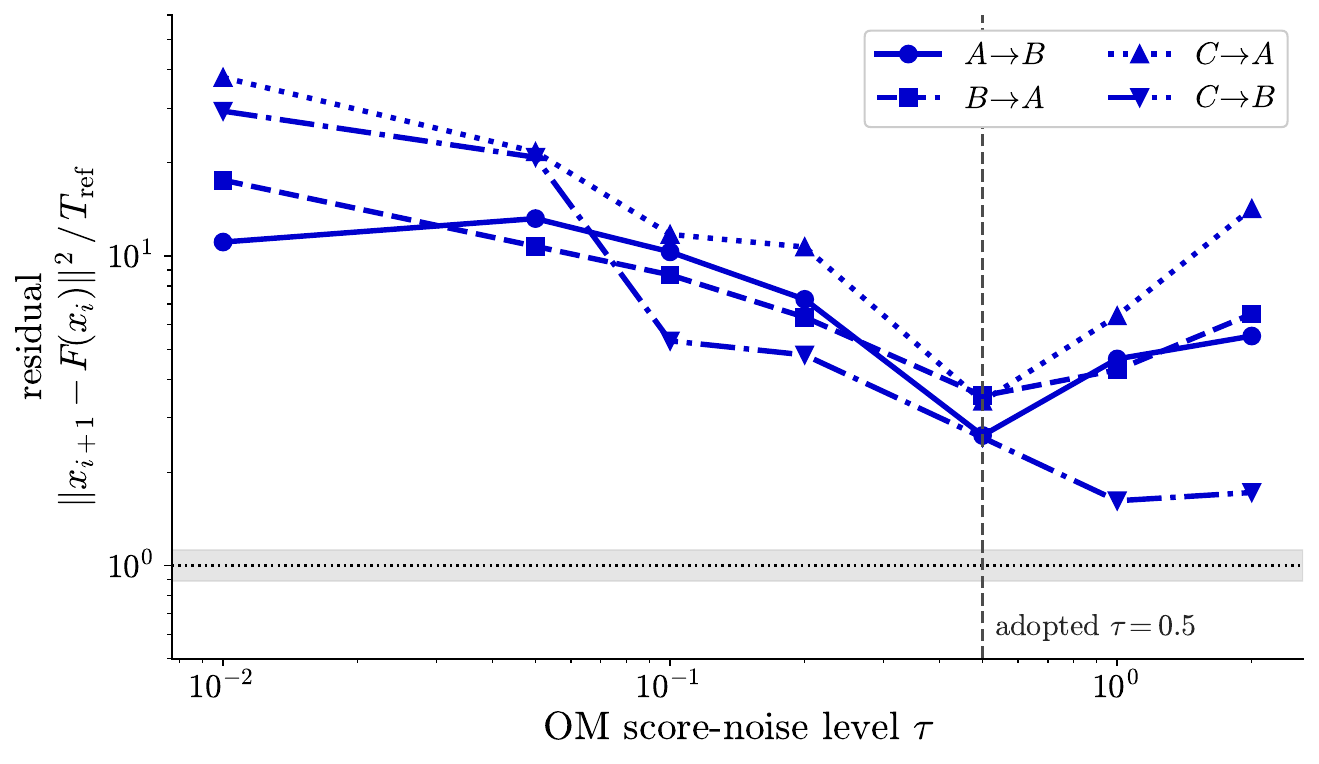}
  \caption{\textbf{Residual of Onsager--Machlup paths against the score-noise level $\tau$ (Text~S9).}
  Residual $R$ of main-text Equation~7 for the first initial condition of each
  ordered pair, against the noise level $\tau$ at which the emulator's score
  enters the action. The adopted value of $\tau=0.5$ is dashed. The band is the 16th to 84th percentile range of the residual over all
  $200$-day windows of the control run of the HM model,
  and the dotted line marks $1$. The residual is smallest at $\tau=0.5$ for
  $A\!\to\!B$, $B\!\to\!A$ and $C\!\to\!A$.}
  \label{fig:S-tauscan}
\end{figure}

The optimized path depends on the score-noise level $\tau$ at which the
emulator's score enters the action of main-text Equation~4. We repeat the
optimization at $\tau\in\{0.01,0.05,0.1,0.2,0.5,1,2\}$ for the first initial
condition of each ordered pair, with all other settings as in the main text.
The residual is smallest at the adopted $\tau=0.5$ for $A\!\to\!B$,
$B\!\to\!A$ and $C\!\to\!A$, and at $\tau=1$ for $C\!\to\!B$
(Figure~\ref{fig:S-tauscan}).

\end{document}